\documentclass[11pt,a4paper]{article}
\usepackage[margin=22mm,headheight=14pt]{geometry}
\usepackage[T1]{fontenc}
\usepackage{lmodern}
\usepackage[british]{babel}
\usepackage{amsmath,amssymb}
\usepackage{booktabs,microtype,xcolor,placeins,flafter}
\usepackage{fancyhdr}
\usepackage[colorlinks=true,linkcolor=blue!45!black,citecolor=blue!45!black,
 urlcolor=blue!45!black,pdfauthor={Roberto Tateo},
 pdftitle={Ultraviolet coefficients from a cubic differential equation: the scaling Lee--Yang model}]{hyperref}
\numberwithin{equation}{section}
\newcommand{\eq}{\begin{equation}}
\newcommand{\en}{\end{equation}}
\allowdisplaybreaks[2]
\makeatletter
\renewcommand{\author}[2][]{%
  \gdef\@author{#2\textsuperscript{#1}}}
\newcommand{\affiliation}[2][]{%
  \gdef\ly@affiliation{\textsuperscript{#1}#2}}
\newcommand{\emailAdd}[1]{\gdef\ly@email{#1}}
\renewcommand{\maketitle}{%
  \thispagestyle{plain}
  \begin{center}
  {\LARGE\bfseries \@title\par}
  \vspace{10pt}
  {\large \@author\par}
  \vspace{5pt}
  {\small\itshape \ly@affiliation\par}
  \vspace{4pt}
  {\small\href{mailto:\ly@email}{\texttt{\ly@email}}\par}
  \end{center}
  \vspace{3pt}}
\makeatother

\title{Ultraviolet coefficients from a cubic differential equation: the scaling Lee--Yang model}
\author[a]{Roberto Tateo}
\affiliation[a]{Dipartimento di Fisica, Universit\`a di Torino
and INFN, Sezione di Torino,\\
Via Pietro Giuria 1, I-10125 Torino, Italy}
\emailAdd{roberto.tateo@unito.it}

\begin{document}
\maketitle
\begin{abstract}
We study the ground-state energy of the scaling Lee--Yang model on a
circle. For small circumference the energy can be expanded about the
conformal point. The coefficients of this expansion are fixed in
principle by conformal perturbation theory, but they are hard to
compute beyond the lowest orders. We show that the massive ODE/IM
correspondence offers an alternative: at each order the problem reduces
to a Schr\"odinger equation with a cubic potential, and the only
information required is the logarithmic derivative at the origin of
the solution which decays along the positive real axis. Each coefficient can then be
computed numerically, to very high precision, from the power series of
the solutions: the calculation is purely algebraic, and no integral
has to be evaluated. We also obtain an exact representation of the
Taylor coefficients of this logarithmic derivative, as convergent
series whose terms are built from ratios of Gamma functions. This representation is not
restricted to the cubic case: we derive it for a potential given by an arbitrary
positive power of the coordinate, perturbed by sufficiently low powers. We give the first twelve coefficients to twenty
significant digits; the six which were known from the thermodynamic
Bethe ansatz are reproduced within their quoted errors, and the first
three agree to more than eighty digits with closed formulae. Finally, the behaviour of the first
sixty coefficients is consistent with the square-root branch point at
which, for the opposite sign of the coupling, the ground state meets
the first excited state.
\end{abstract}

\section{Introduction}
\label{art:introduction}

The scaling Lee--Yang model is one of the simplest integrable quantum
field theories in two dimensions. It describes the scaling region near
the Yang--Lee edge singularity~\cite{Cardy1985YangLee}, its spectrum
consists of a single massive particle~\cite{Cardy:1989fw}, and it can
be viewed as a perturbation of a non-unitary conformal field theory by
its only non-trivial primary field. It is a standard testing ground
for the methods used to study integrable models in finite
volume~\cite{YurovZamolodchikov1990,Zamolodchikov1990TBA,BLZ1997FiniteVolume,DoreyTateo1996Excited}.

Let the model be defined on a circle of circumference $R$, and let $m$
be the mass of the particle. The ground-state energy $E(R)$ can be
found, for any value of $r=mR$, by solving the thermodynamic Bethe
ansatz (TBA) equation~\cite{Zamolodchikov1990TBA}. At small $r$ it is
convenient to work with the scaling function $c_{\rm eff}(r)$, which can
be expanded about the conformal
point~\cite{Zamolodchikov1990TBA,KlassenMelzer1991}:
\eq
 c_{\rm eff}(r)\equiv-\frac{6R}{\pi}\,E(R)
 =\frac25-\frac{\sqrt3}{2\pi}\,r^2+\sum_{n\ge1}a_n\,r^{12n/5}.
 \label{art:energy-expansion}
\en
The first term is the value at the conformal point, and the term
proportional to $r^2$ is related to the bulk energy. We shall call
$a_n$ the ultraviolet coefficients, since they describe the model at
short distances. In conformal perturbation theory $a_n$ is given by an
integral of a correlation function with $n$ insertions of the
perturbing field~\cite{KlassenMelzer1991}, and these integrals quickly become difficult to
evaluate as $n$ grows. The first coefficient is known in closed form,
thanks to the exact relation between the coupling and the
mass~\cite{Zamolodchikov1995Mass}, and the following ones have been
estimated by fitting numerical solutions of the TBA
equation~\cite{Zamolodchikov1990TBA,KlassenMelzer1991}. More recently,
starting from the TBA equation, the first coefficient has been
expressed through integrals which were evaluated
numerically~\cite{BajnokJanik2022}, and a similar approach was
developed for the sine-Gordon model and its reductions to minimal
models~\cite{Hegedus2025UV,HegedusRoth2026UV,HegedusRoth2026Tetra}.

In this paper the coefficients $a_n$ are computed from an ordinary
differential equation, by means of the ODE/IM
correspondence~\cite{DoreyTateo1999ODE,BLZ2001Spectral,Dorey:2007zx}.
For the Lee--Yang conformal field theory the relevant equation is a
Schr\"odinger equation with a cubic potential. In the massive
case~\cite{GaiottoMooreNeitzke2013,AldayGaiottoMaldacena2011,LukyanovZamolodchikov2010,Lukyanov2011YY,DoreyDunningNegroTateo2020}
it is replaced by a pair of compatible linear equations, one in a
complex coordinate $z$ and one in its conjugate $\bar z$. Their
coefficients are built from a particular solution $\eta(z,\bar z)$ of
the modified sinh-Gordon equation
\eq
 \partial_z\partial_{\bar z}\eta
 =e^{2\eta}-p(z,\lambda)\,p(\bar z,\lambda)\,e^{-2\eta},\qquad
 p(z,\lambda)=z^3-\lambda,
 \label{v74:intro-mshg}
\en
where the real parameter $\lambda$ is proportional to $r^{6/5}$. The
polynomial $p(z,\lambda)$ enters the first linear equation, and
$p(\bar z,\lambda)$ the second one.

Our main observation is that this problem becomes much simpler at
small $r$. We treat $z$ and $\bar z$ as independent, and replace
$p(\bar z,\lambda)$ by $p(\bar z,\mu)$, where $\mu$ is a new
parameter. The second coordinate, $\bar z$, can then be set to zero. There, the
first linear equation reduces to a Schr\"odinger equation in $z$, whose
potential is $p(z,\lambda)$ plus a correction built from the
field~\cite{LukyanovZamolodchikov2010}, while the second linear
equation carries its solutions back to the physical value of $\bar z$.
At
each order in $\lambda$ and $\mu$ this correction is a polynomial in
$z$, and a change of variable, from $z$ to a new coordinate $x$ which
coincides with $z$ when $\mu=0$, brings the equation to the form
\eq
 \left[-\frac{d^2}{dx^2}+x^3+Q(\lambda,\mu)\,x-P(\lambda,\mu)\right]y(x)=0 .
 \label{art:cubic-equation}
\en
Here $P$ and $Q$ do not depend on $x$: they are power series in
$\lambda$ and $\mu$, and they provide the
coefficients of the double series expansion of
the solution of the TBA equation conjectured
in~\cite{DoreyTateo1998Excited}, as we explain in
Section~\ref{art:bridge:energy-coefficients}. These series are fixed, order by order,
by a symmetry which exchanges the two linear equations, and the
coefficients $a_n$ are then read off from the expansion of $Q$. The
solution of the modified sinh-Gordon equation never has to be
computed: the only information required is
the logarithmic derivative at $x=0$ of the solution
of~\eqref{art:cubic-equation} which decays at large positive $x$, as a
function of $P$ and $Q$. Its Taylor coefficients are easily computed
to very high accuracy by summing the power series of the solutions at
a large but finite value of $x$, and no integral has to be
evaluated. In the limit of infinite $x$, the same series give the
coefficients exactly, as convergent series whose terms are built from
ratios of Gamma functions. We derive this representation for a potential given by an arbitrary
positive power of the coordinate, perturbed by sufficiently low powers.

We give the first twelve coefficients to twenty significant digits.
Six of them can be compared with the TBA results
of~\cite{KlassenMelzer1991}, and they agree within the errors quoted
there. The first two coefficients are also obtained in closed form
(for the second one we do not reproduce the calculation), and they agree
with conformal perturbation theory, which also leads us to propose a
closed formula for the third one. Our numerical values reproduce the
three formulae to more than eighty digits. Finally, the first sixty
coefficients are consistent with a square-root branch point, at which
the ground state meets the first excited state when the coupling has
the opposite sign.

Section~\ref{art:model} recalls the small-$r$ expansion and fixes our
conventions. Section~\ref{v4:recipe} states our result.
Section~\ref{v52:analytic} gives the Gamma-sum representation for a
general monomial potential. Section~\ref{art:numerics} specialises it
to the cubic equation, and presents the numerical calculation and its
results. Sections~\ref{v4:recipe}--\ref{art:numerics} only involve the
differential equation. The result is derived from the
massive ODE/IM correspondence in Section~\ref{art:bridge-main}, and
Section~\ref{art:conclusions} contains our conclusions. The decay of
the transported solutions, which is used in the derivation, is proved
in Appendix~\ref{v4:app-technical}, and Appendix~\ref{v52:gamma-appendix}
contains the proof of the Gamma-sum representation.

\section{The ground-state energy at small volume}
\label{art:model}

We begin by collecting the properties of the model that will be needed
later. The conformal point is described by a non-unitary minimal
model. Its central charge $c$, the conformal weights $(h,\bar h)$ of
its only non-trivial primary field, and the effective central charge
$c_{\rm eff}(0)$ are~\cite{Cardy1985YangLee}
\eq
 c=-\frac{22}{5},\qquad (h,\bar h)=(-1/5,-1/5),\qquad
 c_{\rm eff}(0)=c-12(h+\bar h)=\frac25 .
 \label{art:conformal-data}
\en
Since the conformal weights are negative, the state of lowest energy
on a circle is not the conformal vacuum, but the state associated with
the non-trivial primary field. Its energy
is~\cite{Blote:1986,Affleck:1986}
\eq
 E_{\rm CFT}(R)=\frac{2\pi}{R}\left(h+\bar h-\frac{c}{12}\right)
              =-\frac{\pi}{6R}c_{\rm eff}(0).
 \label{v4:cft-energy}
\en

The massive model is obtained by perturbing the conformal theory with
the same primary field. The scaling dimension of this field is
$h+\bar h=-2/5$, so
that the corresponding coupling has mass dimension
$12/5$. Since the mass $m$ of the particle is the only
scale of the model, the coupling is proportional to $m^{12/5}$, and
perturbation theory on a circle of circumference $R$ is an expansion
in powers of the coupling times $R^{12/5}$, that is of $r^{12/5}$.

In the TBA the energy is measured relative to its bulk part, so that
the ground-state energy $E(R)$ vanishes as $R\to\infty$. With this
normalisation the small-$r$ expansion contains, besides the powers of
$r^{12/5}$ generated by perturbation theory, a term proportional to
$r^2$~\cite{Zamolodchikov1990TBA,KlassenMelzer1991}:
\eq
 R\,E(R)=-\frac{\pi}{15}+\frac{r^2}{4\sqrt3}
          +\sum_{n\ge1}e_n\,r^{12n/5}.
 \label{art:energy-expansion-energy}
\en
The second term is $-e_\infty R^2$, where
\eq
 e_\infty=-\frac{m^2}{4\sqrt3}
 \label{rev:bulk}
\en
is the bulk energy density of the
model~\cite{Zamolodchikov1990TBA}. The scaling function $c_{\rm eff}(r)$
of~\eqref{art:energy-expansion} is obtained by multiplying
\eqref{art:energy-expansion-energy} by $-6/\pi$. At $r=0$ it reduces
to the effective central charge, and its coefficients are
\eq
 a_n=-\frac6\pi\,e_n.
 \label{rev:an-en}
\en
The coefficients $e_n$, or equivalently $a_n$, are the quantities that
we want to compute.

\section{The ultraviolet coefficients from the cubic equation}
\label{v4:recipe}

In this section we state our result, which only involves the cubic
equation~\eqref{art:cubic-equation}. Its derivation is given in
Section~\ref{art:bridge-main}. Until Section~\ref{v4:recipe:reflection}
we regard $P$ and $Q$ as two arbitrary complex numbers.

\subsection{The slope and the Stokes ratio}
\label{v4:recipe:slope}

A solution of a differential equation which decays exponentially at
infinity inside a given sector of the complex plane is called
\emph{subdominant} in that sector. Let $y(x;P,Q)$ be the solution of
the cubic equation~\eqref{art:cubic-equation} which is subdominant on
the positive real axis, that is the solution which tends to zero as
$x\to+\infty$. It is unique up to its normalisation, since every solution which is
not proportional to it grows exponentially in this limit. We define
its logarithmic derivative at the origin,
\eq
 \mathfrak m(P,Q)=\frac{y'(0;P,Q)}{y(0;P,Q)},
 \label{art:bridge-cubic-slope}
\en
where the prime denotes a derivative with respect to $x$. We shall
call $\mathfrak m$ the \emph{slope}. It does not depend on the
normalisation of $y$, and it is analytic near $P=Q=0$, where $y(0)$
does not vanish~\cite{Sibuya:1984fe}. We write its Taylor expansion as
\eq
 \mathfrak m(P,Q)=\sum_{i,j\geq0}\mathfrak m_{ij}P^iQ^j .
 \label{v141:slope-taylor}
\en
At $P=Q=0$ the
solution $y$ is a modified Bessel function of the second
kind~\cite{NISTHandbook2010}:
\eq
 y(x;0,0)\propto\sqrt x\,K_{1/5}(2x^{5/2}/5).
 \label{art:bessel-solution}
\en
This function is positive, and it is convex, because its second
derivative is $x^3$ times the function itself. Its derivative
therefore increases with $x$, and it tends to zero at infinity, where
the function decays: hence it is negative for all $x\geq0$. In
particular, the slope at $P=Q=0$, which is the coefficient
$\mathfrak m_{00}$, is negative.
At $Q=0$ the slope is equal, up to a sign, to the ratio of the two
spectral determinants of~\cite{Dorey:1999uk}. The value and
the derivative at the origin of the subdominant solution of a
polynomial potential were also used as spectral data
in~\cite{Voros1999Exact}.

In the complex plane of $x$ the cubic equation has five sectors in
which a solution can be subdominant. The reason is that at large $|x|$
its solutions behave as $\exp(\pm2x^{5/2}/5)$, up to factors which
vary more slowly, and the two exponentials exchange their roles when
$x$ is rotated by an angle $2\pi/5$. The sectors have this opening
angle, and they are centred on the rays $\arg x=2\pi k/5$, where $k$
is an integer defined modulo five. The solution which is subdominant
in the $k$-th sector is obtained from $y$ by a
rotation~\cite{Sibuya:1984fe,Sibuya:1975}:
\eq
 y\bigl(\omega^{-k}x;\omega^{2k}P,\omega^{3k}Q\bigr),
 \qquad \omega=e^{2\pi i/5}.
 \label{art:detail-035}
\en
This function solves the cubic equation with the original $P$ and
$Q$. Indeed, under the substitutions in~\eqref{art:detail-035} the
three terms of the potential acquire the same phase $\omega^{2k}$,
since $\omega^5=1$, and this phase is compensated by the factor
$\omega^{-2k}$ which comes from the second derivative with respect to
$x$. The first derivative brings the factor $\omega^{-k}$, so that the
slope at the origin of this solution is
\eq
 \mathfrak m^{(k)}(P,Q)=\omega^{-k}\,
 \mathfrak m(\omega^{2k}P,\omega^{3k}Q).
 \label{art:stokes-slopes}
\en
For $k=0$ this is the slope $\mathfrak m$ itself. From the other four
slopes we form the combination~\cite{Dorey:1999uk}
\eq
 T(P,Q)=-\frac{(\mathfrak m^{(4)}-\mathfrak m^{(1)})(\mathfrak m^{(2)}-\mathfrak m^{(3)})}
 {(\mathfrak m^{(2)}-\mathfrak m^{(1)})(\mathfrak m^{(4)}-\mathfrak m^{(3)})}.
 \label{art:stokes-crossratio}
\en
This is a cross-ratio, and it has a simple meaning. To explain it, we
write each solution as a linear combination of the two solutions which
are equal to one and to zero at the origin, with derivatives zero and
one respectively. The ratio of the two coefficients is then
$y'(0)/y(0)$, which is the slope of the solution, defined as in~\eqref{art:bridge-cubic-slope}.
In any other basis of two independent solutions, the ratio of the
coefficients is a fractional linear function of the slope, and this
function is the same for all solutions. Since a cross-ratio does not change when its
four entries are transformed by the same fractional linear
transformation, the function $T$ can also be computed from the ratios
of the coefficients of the four solutions, in an arbitrary basis. It
is therefore a property of the four subdominant solutions involved
in~\eqref{art:stokes-crossratio}, considered up to their
normalisation.

A cross-ratio is built from four objects, so that one of the five
solutions has to be left out. We leave out the solution with $k=0$,
because the other four labels are exchanged in pairs when $k$ is
replaced by $-k$, and \eqref{art:stokes-crossratio} is not affected by
this operation. For real $P$ and $Q$ this relabelling is the effect of
complex conjugation, which maps the $k$-th sector, and its subdominant
solution, to the $(-k)$-th one; hence $T$ is real. In Section~\ref{art:bridge-main}
the same relabelling will correspond to the exchange of the two linear
equations of the massive problem. Leaving out the solution with $k=0$
loses no information, provided that $T$ is known as a function of both
$P$ and $Q$. Indeed, by \eqref{art:stokes-slopes}, when $P$ and $Q$
are replaced by $\omega^2P$ and $\omega^3Q$ the slope
$\mathfrak m^{(k)}$ becomes $\omega\,\mathfrak m^{(k+1)}$, and the common
factor cancels in a cross-ratio. The cross-ratios in which a different
solution is left out are therefore obtained from $T$ by rotating its
arguments.

With suitably normalised
solutions $T$ is the Stokes multiplier\footnote{Any three solutions of
a second-order linear equation are linearly dependent. If $y_k$
denotes the solution~\eqref{art:detail-035}, with a suitable
normalisation, then $y_{k-1}+y_{k+1}$ is proportional to $y_k$, and the
proportionality coefficient is called a Stokes
multiplier~\cite{Sibuya:1984fe,Sibuya:1975}.} which relates
three consecutive
solutions \eqref{art:detail-035}, and cross-ratios of this kind have
been used to express the functional relations of integrable models,
such as the
Y-systems~\cite{Dorey:1999uk,GliozziTateo1996,Masoero:2010is}. Since we
always use $T$ in the form~\eqref{art:stokes-crossratio}, which does
not depend on the normalisation of the solutions, we shall
call it the \emph{Stokes ratio}, and write its Taylor
expansion as
\eq
 T(P,Q)=\sum_{i,j\geq0}T_{ij}\,P^iQ^j,\qquad
 T_{00}=\varphi\equiv\frac{1+\sqrt5}{2}.
 \label{rev:stokes-taylor}
\en
The first coefficient is the golden ratio. Indeed, at $P=Q=0$ the five
slopes are $\omega^{-k}\mathfrak m_{00}$. They are all distinct, so that the
denominator of \eqref{art:stokes-crossratio} does not vanish near this
point, and the factor $\mathfrak m_{00}$ cancels in the cross-ratio. Each of the
four differences can be written as
\eq
 \omega^{-k}-\omega^{-k'}
 =2i\sin\frac{\pi(k'-k)}5\;\omega^{-(k+k')/2}.
 \label{v4:C00}
\en
In the numerator of~\eqref{art:stokes-crossratio} both differences
have $k+k'=5$, while in the denominator $k+k'$ is equal to $3$ and
to $7$. In both cases the two sums add up to ten, so that the product
of the two phases in~\eqref{v4:C00} is $\omega^{-5}=1$, and the factors
$2i$ cancel in the ratio. Only the sines remain, and with the minus
sign in~\eqref{art:stokes-crossratio} we find
\eq
 T(0,0)=\frac{\sin(3\pi/5)}{\sin(\pi/5)}=\frac{\sin(2\pi/5)}{\sin(\pi/5)}
 =2\cos\frac\pi5=\varphi .
 \label{v142:golden-ratio}
\en

The five cross-ratios which are obtained from $T$ by rotating its
arguments are not independent, since five points on a line have only
two independent cross-ratios. Indeed, they satisfy
\eq
 T(P,Q)\,T(\omega^2P,\omega^3Q)=1+T(\omega P,\omega^4Q).
 \label{v4:T-system}
\en
This is the simplest case of the expression of the Y-systems through
cross-ratios discussed in~\cite{GliozziTateo1996}. At $P=Q=0$ it reduces
to $\varphi^2=1+\varphi$. To derive it, note that
by~\eqref{art:stokes-slopes} the functions $T(\omega^2P,\omega^3Q)$ and
$T(\omega P,\omega^4Q)$ are the cross-ratios~\eqref{art:stokes-crossratio}
with all the labels $k$ shifted by one and by three, respectively. In
the product on the left-hand side the slope $\mathfrak m^{(3)}$
cancels, and the two sides of~\eqref{v4:T-system} have the same
denominator. Removing it, the relation reduces to
\eq
 (\mathfrak m^{(4)}-\mathfrak m^{(1)})(\mathfrak m^{(0)}-\mathfrak m^{(2)})
 =(\mathfrak m^{(0)}-\mathfrak m^{(4)})(\mathfrak m^{(2)}-\mathfrak m^{(1)})
 -(\mathfrak m^{(2)}-\mathfrak m^{(4)})(\mathfrak m^{(0)}-\mathfrak m^{(1)}),
 \label{v4:T-system-identity}
\en
which holds for any four numbers.

\subsection{The reflection relation and the energy}
\label{v4:recipe:reflection}

So far $P$ and $Q$ have been arbitrary. For the scaling Lee--Yang
model they are functions of the parameters $\lambda$ and $\mu$
introduced in Section~\ref{art:introduction}: $\lambda$ appears in the
first linear equation of the massive problem, and $\mu$ in the second
one. For the model on a circle $\mu=\lambda$, but it will be essential
to treat them as two independent variables.

In Section~\ref{art:bridge-main} we shall derive three statements
about $P$ and $Q$. Here we take them as our starting point, and show
that they are sufficient to determine the coefficients $a_n$.

\emph{Statement (I).} $P$ and $Q$ are power series in $\lambda$ and
$\mu$, in which only certain powers appear:
\begin{align}
 P(\lambda,\mu)&=\lambda+
 \sum_{\substack{j>i\ge0\\j-i\equiv4\ ({\rm mod}\ 5)}}
                  p_{ij}\lambda^i\mu^j,
 \label{art:bridge-support-P}\\
 Q(\lambda,\mu)&=
 \sum_{\substack{j>i\ge0\\j-i\equiv1\ ({\rm mod}\ 5)}}
                  q_{ij}\lambda^i\mu^j.
 \label{art:bridge-support}
\end{align}
The first terms are
\eq
 P=\lambda+p_{04}\mu^4+\cdots,\qquad
 Q=q_{01}\mu+q_{12}\lambda\mu^2+\cdots.
 \label{v4:first-terms}
\en
The coefficients $p_{ij}$ and $q_{ij}$ are numbers, fixed by the model
but not yet known. The
restrictions on the powers, which will be derived in
Section~\ref{art:bridge:coordinate-reduction} from the invariance of
the massive problem under rotations, have two consequences which will be
used below. First, the difference $j-i$ is equal to $4$ modulo $5$ in
all the terms of $P$, and to $1$ modulo $5$ in all the terms of $Q$. A
given monomial $\lambda^i\mu^j$ can therefore appear in one of the two
series, but not in both. Second, apart from the first term of $P$, the
power of $\mu$ is always larger than the power of $\lambda$.

\emph{Statement (II).} When $P$ and $Q$ are replaced by the two
series, the Stokes ratio of Section~\ref{v4:recipe:slope} becomes a
function of $\lambda$ and $\mu$, which is symmetric under the exchange
of the two variables:
\eq
 T\bigl(P(\lambda,\mu),Q(\lambda,\mu)\bigr)
 =T\bigl(P(\mu,\lambda),Q(\mu,\lambda)\bigr).
 \label{art:bridge-reflection}
\en
We shall call this the \emph{reflection relation}. Note that $P$ and
$Q$ are not symmetric under the exchange of $\lambda$ and $\mu$; only
the combination $T(P,Q)$ is.

\emph{Statement (III).} The coefficients $a_n$ of the scaling
function~\eqref{art:energy-expansion} are proportional to particular
coefficients of $Q$:
\eq
 a_n=\frac{24\,q_{n-1,n}}{5\,\mathcal C^{12n/5}},\qquad
 \mathcal C=\frac{2\sqrt{3\pi}\,\Gamma(4/3)}{\Gamma(11/6)}.
 \label{art:explicit:normalisation}
\en
Only the coefficients of the monomials $\lambda^{n-1}\mu^n$ enter
the energy. The constant $\mathcal C$ comes from the
relation between $\lambda$, $\mu$ and $r$, given in
Section~\ref{art:bridge:field-equations}.

Equations \eqref{art:bridge-support-P}--\eqref{art:explicit:normalisation}
are the main result of this paper, and they are used in three steps.
The Taylor coefficients $T_{ij}$ of the Stokes ratio are computed from
the cubic equation, without any reference to $\lambda$ and $\mu$.
Inserting the two series into \eqref{art:bridge-reflection} then gives
equations for the unknown coefficients $p_{ij}$ and $q_{ij}$, which are
solved order by order in Section~\ref{art:bridge:reflection-recursion}.
Finally, \eqref{art:explicit:normalisation} converts each $q_{n-1,n}$
into $a_n$.

\subsection{Solving the reflection relation order by order}
\label{art:bridge:reflection-recursion}

To use the reflection relation we need the first Taylor coefficients
of the Stokes ratio. They can be expressed through the Taylor
coefficients $\mathfrak m_{ij}$ of the slope, which were introduced in
Section~\ref{v4:recipe:slope}. By
\eqref{art:stokes-slopes}, the rotated slopes are
\eq
 \mathfrak m^{(k)}
 =\omega^{-k}\mathfrak m_{00}
  +\omega^k\mathfrak m_{10}P
  +\omega^{2k}\mathfrak m_{01}Q+\cdots.
 \label{v4:rotated-expansion}
\en
To first order, the difference of two rotated slopes is proportional
to the difference of their terms of order zero. Indeed, by the two
identities
\eq
 \omega^k-\omega^{k'}=-\omega^{k+k'}\bigl(\omega^{-k}-\omega^{-k'}\bigr),\qquad
 \omega^{2k}-\omega^{2k'}=\bigl(\omega^k-\omega^{k'}\bigr)\bigl(\omega^k+\omega^{k'}\bigr),
 \label{v142:root-identities}
\en
we find
\eq
 \mathfrak m^{(k)}-\mathfrak m^{(k')}
 =(\omega^{-k}-\omega^{-k'})\,\mathfrak m_{00}
 \left[1-\omega^{k+k'}\,\frac{\mathfrak m_{10}}{\mathfrak m_{00}}\,P
        -\omega^{k+k'}(\omega^k+\omega^{k'})\,
         \frac{\mathfrak m_{01}}{\mathfrak m_{00}}\,Q+\cdots\right].
 \label{rev:slope-differences}
\en
We now collect the four factors of the
cross-ratio~\eqref{art:stokes-crossratio}. The sum $k+k'$ is equal
to five for the two differences in the numerator, and to three and
seven for those in the denominator, and this fixes the phases in the
square brackets. The prefactors of the four differences combine into
$T_{00}$. We take the logarithm of the cross-ratio and add the
first-order terms of the four factors, with a plus sign for the
numerator and a minus sign for the denominator. Since the fifth roots
of unity add up to zero, we find
\eq
 \frac{\partial\log T}{\partial P}\Big|_{P=Q=0}
 =-\bigl(2-\omega^2-\omega^3\bigr)\frac{\mathfrak m_{10}}{\mathfrak m_{00}},
 \qquad
 \frac{\partial\log T}{\partial Q}\Big|_{P=Q=0}
 =\bigl(2-\omega^2-\omega^3\bigr)\frac{\mathfrak m_{01}}{\mathfrak m_{00}}.
 \label{v4:log-derivatives}
\en
The number in brackets is $2+\varphi$, since $\omega^2+\omega^3=-\varphi$.
Multiplying by $T_{00}=\varphi$, we obtain the first-order Taylor
coefficients of the Stokes ratio:
\eq
 T_{10}=-\varphi(2+\varphi)\,\frac{\mathfrak m_{10}}{\mathfrak m_{00}}
 =-(3\varphi+1)\frac{\mathfrak m_{10}}{\mathfrak m_{00}},
 \qquad
 T_{01}=(3\varphi+1)\frac{\mathfrak m_{01}}{\mathfrak m_{00}}.
 \label{art:bridge-stokes-derivatives}
\en
Neither coefficient vanishes. To see this, let $y_0(x)$ be the
solution~\eqref{art:bessel-solution}, which decays at large positive
$x$, normalised by $y_0(0)=1$. Then
\eq
 \mathfrak m_{10}=\int_0^\infty y_0(x)^2\,dx>0,
 \qquad
 \mathfrak m_{01}=-\int_0^\infty x\,y_0(x)^2\,dx<0.
 \label{art:detail-039}
\en
To derive these formulae, consider the solution
$y(x;P,Q)$ of Section~\ref{v4:recipe:slope}, normalised by $y(0)=1$,
and let $\dot y$ be its derivative with respect to $P$ at $P=Q=0$,
while primes denote derivatives with respect to $x$. Differentiating
the cubic equation with respect to $P$, we find $\dot y''=x^3\dot y-y_0$. Multiplying by $y_0$, and subtracting the cubic equation for $y_0$
multiplied by $\dot y$, we obtain
\eq
 \bigl(y_0\,\dot y'-y_0'\,\dot y\bigr)'=-y_0^2.
 \label{rev:wronskian-identity}
\en
The combination in brackets vanishes at infinity, since $y_0$ and
$\dot y$ decay there. At the origin it reduces to
$\dot y'(0)$, since $y_0(0)=1$ and $\dot y(0)=0$, the latter because
$y(0;P,Q)=1$ for all $P$ and $Q$. For the same reason the slope is
$\mathfrak m=y'(0)$, and $\dot y'(0)$ is its derivative with respect
to $P$, that is $\mathfrak m_{10}$. Integrating
from zero to infinity gives the first formula. The second follows
from the derivative with respect to $Q$, for which the
right-hand side of~\eqref{rev:wronskian-identity} is $x\,y_0^2$.

The reflection relation can now be solved for one coefficient of $P$
or $Q$ at a time, in order of increasing degree.
It states that the monomials $\lambda^i\mu^j$ and
$\lambda^j\mu^i$ have the same coefficient in the expansion of the
left-hand side of~\eqref{art:bridge-reflection}. Let $\mathcal K=i+j$ be the total
degree of the monomial $\lambda^i\mu^j$, and
suppose that all the coefficients of $P$ and $Q$ of degree less than
$\mathcal K$ are known. We denote by $T_{<\mathcal K}$ the expansion in
powers of $\lambda$ and $\mu$ of the Stokes ratio computed with these
coefficients only, together with the first term $\lambda$ of $P$. A new
coefficient
$p_{ij}$ of degree $\mathcal K$ changes the Stokes ratio at this degree only
through the term $T_{10}P$ of~\eqref{rev:stokes-taylor}, which
contributes $T_{10}\,p_{ij}\lambda^i\mu^j$. In all the other terms
of~\eqref{rev:stokes-taylor} it is multiplied by at least one further
factor $P$ or $Q$, whose degree is at least one, so that it only
affects higher degrees. In the same way, a new coefficient $q_{ij}$
contributes $T_{01}\,q_{ij}\lambda^i\mu^j$. By
\eqref{art:bridge-support-P}--\eqref{art:bridge-support} only one of
the two can be present for a given pair $(i,j)$. The coefficient of
$\lambda^i\mu^j$ in the Stokes ratio is thus the one found in
$T_{<\mathcal K}$, plus $T_{10}\,p_{ij}$ or $T_{01}\,q_{ij}$. Moreover $j>i$,
so that no new coefficient multiplies the reflected monomial
$\lambda^j\mu^i$, whose coefficient is the one found in $T_{<\mathcal K}$.
Equating the two, and denoting by $[\lambda^i\mu^j]$ the coefficient of
$\lambda^i\mu^j$ in such an expansion, we obtain
\eq
 p_{ij}=\frac{[\lambda^j\mu^i]T_{<\mathcal K}-[\lambda^i\mu^j]T_{<\mathcal K}}{T_{10}},
 \qquad
 q_{ij}=\frac{[\lambda^j\mu^i]T_{<\mathcal K}-[\lambda^i\mu^j]T_{<\mathcal K}}{T_{01}},
 \label{art:bridge-recursion}
\en
where the first expression applies to the powers allowed in $P$, and
the second to those allowed in $Q$. In words, the new coefficient
removes the asymmetry left by the lower orders. Since $T_{10}$ and
$T_{01}$ do not vanish, the recursion~\eqref{art:bridge-recursion}
determines $P$ and $Q$ uniquely, given statements (I) and (II).

The reflection relation contains more equations than unknowns: at the
powers which are not allowed in
\eqref{art:bridge-support-P}--\eqref{art:bridge-support} there is no
free coefficient, and the relation gives conditions on the Taylor
coefficients of the Stokes ratio. We have checked, with randomly chosen values of the
coefficients $\mathfrak m_{ij}$, that these conditions are satisfied for
any slope, so that they do not test the values of the
$\mathfrak m_{ij}$.

The first steps are easily worked out. By \eqref{v4:first-terms}, up
to degree three the two series are $P=\lambda$ and
$Q=q_{01}\mu+q_{12}\lambda\mu^2$. We insert them into the Taylor
expansion~\eqref{rev:stokes-taylor} of the Stokes ratio, and collect
the terms of the same degree:
\eq
 \begin{aligned}
 T={}&T_{00}+\bigl(T_{10}\,\lambda+T_{01}q_{01}\,\mu\bigr)
     +\bigl(T_{20}\,\lambda^2+T_{11}q_{01}\,\lambda\mu
            +T_{02}q_{01}^2\,\mu^2\bigr)\\[2pt]
     &+\bigl[T_{30}\,\lambda^3+T_{21}q_{01}\,\lambda^2\mu
            +\bigl(T_{12}q_{01}^2+T_{01}q_{12}\bigr)\lambda\mu^2
            +T_{03}q_{01}^3\,\mu^3\bigr]+\cdots.
 \end{aligned}
 \label{v4:T-degree-three}
\en
The reflection relation requires this expression to be symmetric under
the exchange of $\lambda$ and $\mu$. At degree one the coefficients of
$\lambda$ and $\mu$ must be equal, and this fixes the first
coefficient:
\eq
 q_{01}=\kappa\equiv\frac{T_{10}}{T_{01}}.
 \label{rev:q01}
\en
At degree two the term proportional to $\lambda\mu$ is symmetric by
itself, and there are no new coefficients. The comparison of
$\lambda^2$ with $\mu^2$ gives
\eq
 T_{20}=\kappa^2\,T_{02},
 \label{rev:consistency}
\en
which is the simplest of these conditions. At degree
three the monomials $\lambda^2\mu$ and $\lambda\mu^2$ must have the
same coefficient in~\eqref{v4:T-degree-three}, with $q_{01}$ given
by~\eqref{rev:q01}. This determines the next coefficient,
\eq
 q_{12}=\frac{\kappa T_{21}-\kappa^2 T_{12}}{T_{01}},
 \label{art:bridge-first-coefficients}
\en
while the comparison of $\lambda^3$ with $\mu^3$ gives a second
condition, which relates $T_{30}$ to $T_{03}$. The coefficients of $P$
appear for the first time at degree four. There the monomial $\mu^4$
receives the contributions $T_{04}q_{01}^4$ and $T_{10}p_{04}$, and
the comparison with $\lambda^4$ gives
\eq
 p_{04}=\frac{T_{40}-\kappa^4T_{04}}{T_{10}}.
 \label{v4:p04}
\en
In general, the monomial $\lambda^{n-1}\mu^n$ has total degree $2n-1$.
Since $P$ and $Q$ start at degree one, the recursion
\eqref{art:bridge-recursion} determines $q_{n-1,n}$ from the
coefficients $T_{ij}$ of the Stokes ratio with $i+j\leq2n-1$. The
Stokes ratio is a rational function of the rotated
slopes~\eqref{art:stokes-slopes}, and these coefficients are in turn
fixed by the $\mathfrak m_{ij}$ with $i+j\leq2n-1$. By
\eqref{art:explicit:normalisation}, the computation of $a_n$ is thus
reduced to a finite number of Taylor coefficients of the slope of the
cubic equation.

These coefficients can be obtained in two ways, both based on the
power series of the solutions of the cubic equation at the origin. The
first gives them as convergent series, whose terms are built from
ratios of Gamma functions: this is the Gamma-sum representation,
derived in Section~\ref{v52:analytic} for a general monomial potential.
At first order the series can be summed in closed form, but at higher
orders they converge slowly. The second sums the same power series at
a large but finite value of $x$. Its error decreases exponentially as
this value grows, and it is the method we use to compute the
coefficients $a_n$. Section~\ref{art:numerics} applies both methods to
the cubic equation, where the first two coefficients are also obtained
in closed form.

\section{The Gamma-sum representation for a general monomial potential}
\label{v52:analytic}
\label{v52:gamma}

In Section~\ref{art:bridge:reflection-recursion} we have seen that each
ultraviolet coefficient is fixed by a finite number of Taylor coefficients
$\mathfrak m_{ij}$ of the slope of the cubic equation. In this section
we show that these Taylor coefficients can be written as convergent
series, whose terms are built from ratios of Gamma functions: this is
the Gamma-sum representation anticipated there. The derivation is the
same for a potential given by an arbitrary positive power of the
coordinate, perturbed by sufficiently low powers, and we give it in
this generality. Only the cubic case is used in the rest of the
paper; what else is needed for the massive problem with a general
power is discussed in Section~\ref{art:conclusions}. Without the perturbation
the solutions of the ODE are Bessel functions, and everything we need
is known in closed form. In each of the following subsections we
therefore first recall this case, and then describe how the
perturbation changes it, order by order in its coefficients.

\subsection{The equation, the slope and the case without the perturbation}
\label{v52:gamma-equation}

We consider the equation
\eq
 \left[-\frac{d^2}{dx^2}+x^{2M}-\mathcal U(x)\right]y(x)=0,
 \qquad x\geq0,
 \label{v52:green-general}
\en
where $M$ is positive, and the perturbation $\mathcal U(x)$ is a finite combination of
non-negative powers of $x$ smaller than $2M$, with small coefficients:
\eq
 \mathcal U(x)=\sum_\alpha \mathcal U_\alpha\,x^\alpha,\qquad
 0\leq\alpha<2M.
 \label{v52:gamma-perturbation}
\en
Here and below $\alpha$ runs over the finite set of powers which
appear in $\mathcal U(x)$. They are real numbers, which need not be
integers; for the cubic equation of Section~\ref{art:numerics} they are
$\alpha=0$ and $\alpha=1$. As in Section~\ref{art:bridge:reflection-recursion}, we
denote by $y$ the solution
which decays at infinity, normalised by $y(0)=1$, and by
$\mathfrak m=y'(0)$ its slope. In this section the perturbation is
always present, unless we explicitly set it to zero. In that case we
add a label zero to the corresponding quantities, as in $y_0$ and
$\mathfrak m_0$. Without the perturbation the decaying solution
is given by a modified Bessel function of the second
kind~\cite{NISTHandbook2010},
\eq
 y_0(x)=\frac{2\sqrt x}{\Gamma(\nu)(2M+2)^{\nu}}\,
 K_\nu\!\left(\frac{x^{M+1}}{M+1}\right),
 \qquad \nu=\frac1{2M+2}.
 \label{v52:green-bessel}
\en
To find its slope, we write $K_\nu$ in terms of the modified Bessel
functions of the first kind $I_{\pm\nu}$, and use their behaviour at small
argument~\cite{NISTHandbook2010}:
\eq
 K_\nu(z)=\frac{\pi}{2\sin\pi\nu}\bigl[I_{-\nu}(z)-I_{\nu}(z)\bigr],
 \qquad
 I_{\pm\nu}(z)=\frac{(z/2)^{\pm\nu}}{\Gamma(1\pm\nu)}
 \bigl[1+O(z^2)\bigr].
 \label{v52:green-small-z}
\en
In~\eqref{v52:green-bessel} the argument of $K_\nu$ is
$x^{M+1}/(M+1)$, so that the factor $(z/2)^{\pm\nu}$
of~\eqref{v52:green-small-z} is proportional to $x^{\pm1/2}$: $I_{-\nu}$
gives the constant term of $y_0$, and $I_{\nu}$ the term linear in
$x$. Using Euler's reflection formula
$\Gamma(\nu)\Gamma(1-\nu)=\pi/\sin\pi\nu$, we find that the constant
term is equal to one, and that the slope is
\eq
 \mathfrak m_0=y_0'(0)=(2M+2)^{-2\nu}\,\frac{\Gamma(-\nu)}{\Gamma(\nu)}.
 \label{v52:green-slope0}
\en

\subsection{The solutions fixed at the origin and their growth at large \texorpdfstring{$x$}{x}}
\label{v52:gamma-growth-section}

The slope is a property of the origin, while the decaying solution is
fixed by its behaviour at infinity. To relate the two, we use the two
solutions $\chi_{-\nu}$ and $\chi_{+\nu}$
of~\eqref{v52:green-general} which are fixed by the following
conditions at the origin:
\eq
 \chi_{-\nu}(0)=1,\qquad\chi_{-\nu}'(0)=0,\qquad
 \chi_{+\nu}(0)=0,\qquad\chi_{+\nu}'(0)=1.
 \label{v52:gamma-initial}
\en
Without the perturbation we denote them by $\chi^{(0)}_{\pm\nu}$,
with the label zero of Section~\ref{v52:gamma-equation}. They are
proportional to the functions $\sqrt x\,I_{\pm\nu}$, with the same
argument as in~\eqref{v52:green-bessel}, whose behaviour at the origin
is given by~\eqref{v52:green-small-z}: this explains the labels
$\pm\nu$.
The normalised decaying solution is the combination
\eq
 y=\chi_{-\nu}+\mathfrak m\,\chi_{+\nu},
 \label{v52:gamma-combination}
\en
where $\mathfrak m=y'(0)$ is its slope. Indeed,
by~\eqref{v52:gamma-initial}, the right-hand side is equal to one at
the origin, and its derivative there is $\mathfrak m$. Both terms
of~\eqref{v52:gamma-combination} grow at
large $x$, and the slope is fixed by the requirement that their
growing parts cancel. Without the perturbation this can be seen
directly: the two functions $I_{\pm\nu}(z)$ grow in the same way, as
$e^z/\sqrt{2\pi z}$~\cite{NISTHandbook2010}, and their growing parts
cancel in the difference which gives $K_\nu$ in the first
relation~\eqref{v52:green-small-z}.

With the perturbation, the growth is given by the WKB
approximation~\cite{Olver1974}:
\eq
 \chi_{\pm\nu}(x)\propto\bigl(x^{2M}-\mathcal U(x)\bigr)^{-1/4}
 \exp\Bigl(\int^x\!\sqrt{x'^{2M}-\mathcal U(x')}\,dx'\Bigr)
 \bigl(1+o(1)\bigr).
 \label{v52:gamma-wkb}
\en
At large $x$ we expand the square root in powers of the perturbation:
\eq
 \sqrt{x^{2M}-\mathcal U(x)}=x^M-\frac{\mathcal U(x)}{2x^M}
 -\frac{\mathcal U(x)^2}{8x^{3M}}-\cdots.
 \label{v52:gamma-sqrt}
\en
The first term gives the exponent $x^{M+1}/(M+1)$. The second gives,
for each power $\alpha$, a term proportional to $x^{\alpha-M+1}$, which
grows at large $x$ if $\alpha>M-1$; for $\alpha=M-1$ it gives instead a
logarithm, that is a power of $x$ in front of the exponential. The third term
gives the powers $x^{\alpha+\alpha'-3M+1}$, where $\alpha$ and
$\alpha'$ are two powers of the perturbation. For simplicity we assume
that all the powers satisfy
\eq
 \alpha<\frac{3M-1}2 .
 \label{v52:gamma-assumption}
\en
Then these terms vanish at large $x$, and so do the terms of higher
order in the perturbation. The prefactor in~\eqref{v52:gamma-wkb}
reduces to $x^{-M/2}$. Keeping only the terms which do not vanish at
large $x$, we find
\eq
 \chi_{\pm\nu}(x)\propto x^{-M/2-\mathcal U_{M-1}/2}
 \exp\Bigl(\frac{x^{M+1}}{M+1}
 -\sum_{\alpha>M-1}\frac{\mathcal U_\alpha\,x^{\alpha-M+1}}{2(\alpha-M+1)}\Bigr)
 \bigl(1+o(1)\bigr),
 \label{v52:gamma-growth}
\en
where $\mathcal U_{M-1}=0$ if the perturbation does not contain the
power $x^{M-1}$.
The growth~\eqref{v52:gamma-growth} is the same for $\chi_{-\nu}$ and
$\chi_{+\nu}$: the two solutions differ only by the coefficients in
front of it, and in Section~\ref{v52:gamma-limit} the slope will be
obtained from the ratio of these coefficients.

\subsection{Solving the recurrence which follows from the differential equation}
\label{v52:gamma-series}

To find the coefficients of the growing parts, we now construct the
solutions $\chi_{\pm\nu}$ at the origin. Like any solution of the
ODE~\eqref{v52:green-general}, they can be expanded there in powers of
$x$, in general not integer, by a simple extension of the Frobenius
method~\cite{BenderOrszag1978}. The same power series are the basis of the numerical
calculation of Section~\ref{art:numerics:endpoint}. To see how the
terms of these series are generated, we write the differential
equation~\eqref{v52:green-general} as $y''=(x^{2M}-\mathcal U(x))\,y$.
If a solution contains a term proportional to $x^p$, the right-hand
side contains terms proportional to $x^{p+2M}$ and to $x^{p+\alpha}$.
Since the second derivative lowers the power of $x$ by two, these must
be matched on the left-hand side by terms of the solution with powers
higher by two. Each application of the term
$x^{2M}$ of the potential, that is a multiplication by $x^{2M}$
followed by two integrations, therefore raises the power of $x$ by
$2M+2$, and each application of a term $-\mathcal U_\alpha x^\alpha$
raises it by $\alpha+2$. It is convenient to measure these increments
in units of $2M+2$, the increment of $x^{2M}$:
\eq
 d_\alpha=\frac{\alpha+2}{2M+2}.
 \label{v52:gamma-increment}
\en
A term of the expansion is labelled by the number $\ell$ of
applications of $x^{2M}$, and by the ordered sequence
$(\alpha_1,\dots,\alpha_n)$ of the powers of the perturbation which
are applied: $\alpha_1$ is the first power applied, $\alpha_s$ the
$s$-th one, and $n$ is their total number. Each $\alpha_s$ is one of
the powers in~\eqref{v52:gamma-perturbation}, and the same power can
appear several times. For the cubic equation each $\alpha_s$ is $0$ or
$1$: the sequence $(1,0,0)$, for instance, describes one application of
$Qx$ followed by two applications of $-P$. The order matters. Two
sequences which differ by a permutation of the $\alpha_s$ give the same
power of $x$, which is fixed by the total increment $D$, but in general
different coefficients: as we shall see, the coefficient of a term
depends on the partial sums
\eq
 D_s=d_{\alpha_1}+\dots+d_{\alpha_s},\qquad D_0=0,\qquad D=D_n .
 \label{v52:gamma-partial-sums}
\en
We therefore look for the solutions as the formal expansions
\eq
 \chi_{\pm\nu}(x)=x^{(1\pm1)/2}\sum_{\ell\geq0}\;\sum_{n\geq0}\;
 \sum_{\alpha_1,\dots,\alpha_n}
 \chi^{\pm}_{\ell;\alpha_1\dots\alpha_n}\,x^{N},
 \qquad N=(2M+2)(\ell+D).
 \label{v52:gamma-ansatz}
\en
We keep the terms with different sequences separate, even when their
powers of $x$ coincide: the recurrence below fixes each of them, and their sum
satisfies the differential equation. The term with $\ell=0$ and $n=0$
is $x^{(1\pm1)/2}$, with coefficient one, and all the other terms have
powers of $x$ higher by at least two units. Hence the initial
conditions~\eqref{v52:gamma-initial} are satisfied.

Plugging these formal expansions into the differential
equation~\eqref{v52:green-general}, we find a recurrence for the
coefficients. The term labelled by $\ell$ and $(\alpha_1,\dots,\alpha_n)$
is proportional to $x^{N}$ in $\chi_{-\nu}$ and to $x^{N+1}$ in
$\chi_{+\nu}$. Its second derivative gives the factor
$N(N-1)$ in the first case and $(N+1)N$ in the second, that is
\eq
 N(N\pm1)=(2M+2)^2(\ell+D)(\ell+D\pm\nu).
 \label{v52:gamma-power}
\en
By the differential equation, the second derivative of each solution
is equal to its product with $x^{2M}-\mathcal U(x)$. In this product,
the term labelled by $\ell$ and $(\alpha_1,\dots,\alpha_n)$ is
generated in two ways: by an application of $x^{2M}$ to the term with
the same sequence and $\ell-1$, or by an application of
$-\mathcal U_{\alpha_n}x^{\alpha_n}$ to the term with the same $\ell$
and the sequence $(\alpha_1,\dots,\alpha_{n-1})$. Equating the
coefficients, we find
\eq
 (2M+2)^2(\ell+D)(\ell+D\pm\nu)\,\chi^{\pm}_{\ell;\alpha_1\dots\alpha_n}
 =\chi^{\pm}_{\ell-1;\alpha_1\dots\alpha_n}
 -\mathcal U_{\alpha_n}\,\chi^{\pm}_{\ell;\alpha_1\dots\alpha_{n-1}}.
 \label{v52:gamma-recurrence}
\en
The coefficient of the term with $\ell=0$ and $n=0$ is equal to one, as
we have seen, and the coefficients with a negative $\ell$ are equal to
zero.

To solve this recurrence, consider first the terms
of~\eqref{v52:gamma-ansatz} with $n=0$, which
contain no power of the perturbation. We write $\chi^\pm_\ell$ for
their coefficients. For them the second term
of~\eqref{v52:gamma-recurrence} is absent, and by the functional
equation of the Gamma function, $\Gamma(\ell+1)=\ell\,\Gamma(\ell)$, the
recurrence is solved by
\eq
 \chi^{\pm}_{\ell}=\frac{\Gamma(1\pm\nu)}
 {(2M+2)^{2\ell}\,\Gamma(\ell+1)\,\Gamma(\ell+1\pm\nu)} .
 \label{v52:gamma-bessel-coefficients}
\en
To recognise these series, we introduce the variable
\eq
 Z=\frac{x^{M+1}}{2M+2},
 \label{v52:gamma-z}
\en
in terms of which each term of these series is proportional to a power
of $Z^2$, and we compare them with the power series of the modified
Bessel functions~\cite{NISTHandbook2010},
\eq
 I_{\pm\nu}(2Z)=\sum_{\ell\geq0}
 \frac{Z^{2\ell\pm\nu}}{\Gamma(\ell+1)\,\Gamma(\ell+1\pm\nu)},
 \label{v52:gamma-bessel-series}
\en
whose argument $2Z$ is that of~\eqref{v52:green-bessel}.
The terms with $n=0$, with the coefficients~\eqref{v52:gamma-bessel-coefficients},
contain the same ratios of Gamma functions, and
they form the solutions $\chi^{(0)}_{\pm\nu}$ without the perturbation:
\eq
 \chi^{(0)}_{-\nu}(x)=\Gamma(1-\nu)\,Z^{\nu}I_{-\nu}(2Z),\qquad
 \chi^{(0)}_{+\nu}(x)=\Gamma(1+\nu)\,(2M+2)^{2\nu}Z^{\nu}I_{\nu}(2Z).
 \label{v52:gamma-unperturbed}
\en
The factors in front of the Bessel functions reproduce the prefactor
$x^{(1\pm1)/2}$ of~\eqref{v52:gamma-ansatz}, since
$x=(2M+2)^{2\nu}Z^{2\nu}$ by~\eqref{v52:gamma-z}.

The terms with $n\geq1$ contain the perturbation, and their
coefficients are no longer single ratios of Gamma functions. To solve
the recurrence for them, we take out of each coefficient the same Gamma functions, with $\ell$
shifted by $D$, together with the powers of $2M+2$ and with rescaled
couplings $\widehat{\mathcal U}_\alpha$:
\eq
 \begin{aligned}
 \chi^{\pm}_{\ell;\alpha_1\dots\alpha_n}
 &=\frac{\Gamma(1\pm\nu)\,H^{\pm}_{\alpha_1\dots\alpha_n}(\ell)}
 {(2M+2)^{2\ell+2D}\,\Gamma(\ell+1+D)\,\Gamma(\ell+1+D\pm\nu)}
 \prod_{s=1}^{n}\widehat{\mathcal U}_{\alpha_s},\\
 \widehat{\mathcal U}_\alpha&=-(2M+2)^{2d_\alpha-2}\,\mathcal U_\alpha .
 \end{aligned}
 \label{v52:gamma-normalisation}
\en
The new coefficients $H^\pm$ satisfy a simpler recurrence, which we
derive below, and the couplings are rescaled so that no power of $2M+2$
appears in it. By~\eqref{v52:gamma-bessel-coefficients}, $H^\pm$ is
equal to one for $n=0$. In terms of $H^\pm$ and of $Z$, the
expansion~\eqref{v52:gamma-ansatz} becomes
\eq
 \chi_{\pm\nu}(x)=x^{(1\pm1)/2}\,\Gamma(1\pm\nu)
 \sum_{\ell\geq0}\;\sum_{n\geq0}\;\sum_{\alpha_1,\dots,\alpha_n}
 \frac{H^{\pm}_{\alpha_1\dots\alpha_n}(\ell)}
      {\Gamma(\ell+1+D)\,\Gamma(\ell+1+D\pm\nu)}\,
 Z^{2\ell+2D}
 \prod_{s=1}^{n}\widehat{\mathcal U}_{\alpha_s}.
 \label{v52:gamma-frobenius}
\en
Inserting~\eqref{v52:gamma-normalisation} into the
recurrence~\eqref{v52:gamma-recurrence}, we use the functional
equation on the left-hand side, and the definition of the rescaled
couplings on the right-hand side. We then divide
both sides by the factor which multiplies
$H^{\pm}_{\alpha_1\dots\alpha_n}(\ell)$ on the left-hand side. All the
powers of $2M+2$ and all the couplings cancel, and we find
\eq
 H^{\pm}_{\alpha_1\dots\alpha_n}(\ell)
 =H^{\pm}_{\alpha_1\dots\alpha_n}(\ell-1)
 +\Lambda^{\pm}_{d_{\alpha_n}}(\ell,D)\,
 H^{\pm}_{\alpha_1\dots\alpha_{n-1}}(\ell),
 \label{v52:gamma-transfer}
\en
where the coefficients with $n\geq1$ vanish for $\ell=-1$. As
in~\eqref{v52:gamma-recurrence}, the first term on the right-hand side
comes from $x^{2M}$, and its Gamma functions are the same as on the
left-hand side. The second term comes from the last power of the
perturbation, and its Gamma functions give the ratio
\eq
 \Lambda^{\pm}_d(\ell,D)=
 \frac{\Gamma(\ell+D)\,\Gamma(\ell+D\pm\nu)}
      {\Gamma(\ell+1+D-d)\,\Gamma(\ell+1+D-d\pm\nu)},
 \label{v137:gamma-ratio}
\en
with $d=d_{\alpha_n}$. Indeed, the total increment which appears in the
normalisation~\eqref{v52:gamma-normalisation} of
$H^{\pm}_{\alpha_1\dots\alpha_{n-1}}(\ell)$ is $D_{n-1}=D-d$. Applying~\eqref{v52:gamma-transfer} repeatedly, from
$\ell$ down to zero, we find
\eq
 H^{\pm}_{\alpha_1\dots\alpha_n}(\ell)=\sum_{\ell_n=0}^{\ell}
 \Lambda^{\pm}_{d_{\alpha_n}}(\ell_n,D_n)\,
 H^{\pm}_{\alpha_1\dots\alpha_{n-1}}(\ell_n).
 \label{v52:gamma-one-step}
\en
The same step, applied to $H^{\pm}_{\alpha_1\dots\alpha_{n-1}}(\ell_n)$
and so on down to $n=0$, gives the nested sums
\eq
 H^{\pm}_{\alpha_1\dots\alpha_n}(\ell)=
 \sum_{0\leq\ell_1\leq\dots\leq\ell_n\leq\ell}\;
 \prod_{s=1}^{n}
 \frac{\Gamma(\ell_s+D_s)\,\Gamma(\ell_s+D_s\pm\nu)}
      {\Gamma(\ell_s+1+D_{s-1})\,\Gamma(\ell_s+1+D_{s-1}\pm\nu)}.
 \label{v52:gamma-finite-sums}
\en
The factor labelled by $s$ in~\eqref{v52:gamma-finite-sums} is
$\Lambda^{\pm}_{d_{\alpha_s}}(\ell_s,D_s)$, since
$D_s-d_{\alpha_s}=D_{s-1}$, and $\ell_s$ is the number of applications
of $x^{2M}$ which precede the $s$-th power of the perturbation. We shall
call these finite sums of products of ratios of Gamma functions the
Gamma sums.

\subsection{The slope as the limit of a ratio of Gamma sums}
\label{v52:gamma-limit}

At large $x$ each solution receives contributions from all the
sequences at once. It is therefore convenient to collect the
sums~\eqref{v52:gamma-finite-sums} in the generating functions
\eq
 H^{\pm}_\ell=\sum_{n\geq0}\;\sum_{\alpha_1,\dots,\alpha_n}
 H^{\pm}_{\alpha_1\dots\alpha_n}(\ell)\prod_{s=1}^{n}
 \widehat{\mathcal U}_{\alpha_s},
 \label{v52:gamma-generating}
\en
which are power series in the rescaled couplings
$\widehat{\mathcal U}_\alpha$ of~\eqref{v52:gamma-normalisation}, starting with one.

We now argue that the slope is given by their
ratio at large $\ell$. Consider first the solutions~\eqref{v52:gamma-unperturbed} without
the perturbation. As we have seen in
Section~\ref{v52:gamma-growth-section}, the two Bessel functions grow
in the same way. Hence, by~\eqref{v52:gamma-unperturbed}, the growing
parts cancel in $\chi^{(0)}_{-\nu}+\mathfrak m_0\,\chi^{(0)}_{+\nu}$
when
\eq
 \Gamma(1-\nu)+\mathfrak m_0\,\Gamma(1+\nu)\,(2M+2)^{2\nu}=0,
 \label{v142:growing-cancel}
\en
and by the functional equation of the Gamma function this condition
gives again the slope~\eqref{v52:green-slope0}.

By~\eqref{v52:gamma-bessel-series}, the ratio of two consecutive terms
of the series~\eqref{v52:gamma-unperturbed} is $Z^2/[\ell(\ell\pm\nu)]$, so that at large $Z$
the terms are largest near $\ell=Z$. To describe them near this point,
we use Stirling's formula~\cite{NISTHandbook2010},
\eq
 \log\Gamma(\ell+a)=\Bigl(\ell+a-\frac12\Bigr)\log\ell-\ell
 +\frac12\log2\pi+O\Bigl(\frac1\ell\Bigr),
 \label{v137:stirling}
\en
which holds at large $\ell$ for fixed $a$. For the terms of the two
series it gives
\eq
 \log\frac{Z^{2\ell}}{\Gamma(\ell+1)\,\Gamma(\ell+1\pm\nu)}
 =2\ell\log Z-2\ell\log\ell+2\ell+O(\log\ell)
 =\mathrm{const}-\frac{(\ell-Z)^2}{Z}+\cdots,
 \label{v142:gaussian}
\en
where in the last step we have expanded about the maximum at $\ell=Z$.
Hence the terms are concentrated in a region of width of order
$\sqrt Z$ around $\ell=Z$.

With the perturbation, the terms of~\eqref{v52:gamma-frobenius} with
$n\geq1$ are added, and the term with index $\ell$ of each unperturbed
series is
multiplied by the sum
\eq
 \sum_{n\geq0}\;\sum_{\alpha_1,\dots,\alpha_n}
 \left[\frac{Z^{2D}\,\Gamma(\ell+1)\,\Gamma(\ell+1\pm\nu)}
      {\Gamma(\ell+1+D)\,\Gamma(\ell+1+D\pm\nu)}\right]
 H^{\pm}_{\alpha_1\dots\alpha_n}(\ell)
 \prod_{s=1}^{n}\widehat{\mathcal U}_{\alpha_s}.
 \label{v52:gamma-multiplier}
\en
In this sum the term with $n=0$ is equal to one. By Stirling's
formula~\eqref{v137:stirling}, a ratio $\Gamma(\ell+a)/\Gamma(\ell+b)$
behaves as $\ell^{a-b}$ at large $\ell$, so that the factor in square brackets
is close to $(Z/\ell)^{2D}$, that is to one, for $\ell$ near $Z$. The
sum~\eqref{v52:gamma-multiplier} is then close to $H^\pm_\ell$, and at
large $x$ we have the asymptotic relation
\eq
 \chi_{\pm\nu}(x)\approx\chi^{(0)}_{\pm\nu}(x)\,H^{\pm}_{\ell},
 \label{v52:gamma-approximation}
\en
where $\ell$ is any integer in the region of width of order $\sqrt Z$
around $Z$ found above. The sign $\approx$ means that the ratio of the
two sides tends to one as $x\to\infty$, order by order in the
couplings.

We can now impose that $y$ decays.
By~\eqref{v52:gamma-unperturbed}, the growing parts of
$\chi^{(0)}_{-\nu}$ and $\chi^{(0)}_{+\nu}$ are the same function of
$x$, multiplied by their constant prefactors, and by~\eqref{v142:growing-cancel}
the first is $-\mathfrak m_0$ times the second. Inserting the asymptotic
relation~\eqref{v52:gamma-approximation} into the
combination~\eqref{v52:gamma-combination}, we find that the growing
part of $y$ is that of $\chi^{(0)}_{+\nu}$, multiplied by
\eq
 \mathfrak m\,H^{+}_\ell-\mathfrak m_0\,H^{-}_\ell ,
 \label{v145:growing-y}
\en
up to a factor which tends to one as $x\to\infty$. Since $y$ decays,
this combination must vanish at large $\ell$, and for each Taylor
coefficient in the couplings we find
\eq
 \frac{\mathfrak m}{\mathfrak m_0}
 =\lim_{\ell\to\infty}\frac{H^{-}_\ell}{H^{+}_\ell},
 \label{v52:gamma-slope-limit}
\en
where the ratio is expanded in powers of the couplings before the
limit is taken. This argument is not yet a proof: we have only argued
that the ratio of the two sides of~\eqref{v52:gamma-approximation}
tends to one, and the generating functions themselves may diverge, as
we explain below. In
Appendix~\ref{v52:gamma-appendix} we make the argument precise: under
the assumption~\eqref{v52:gamma-assumption}, which covers the cubic
equation, we prove~\eqref{v52:gamma-slope-limit} and the convergence
of the limit.

The two generating functions~\eqref{v52:gamma-generating} must be
taken at the same value of $\ell$, because they do not always converge
separately. A power of the perturbation with $d_\alpha\geq1/2$, that
is with $\alpha\geq M-1$, makes both of them grow at large $\ell$, by
the common factor
\eq
 \mathcal E_\ell=\exp\Bigl(\sum_{d_\alpha>1/2}\frac{\widehat{\mathcal U}_\alpha\,
 \ell^{2d_\alpha-1}}{2d_\alpha-1}\Bigr)\,
 \ell^{\,\widehat{\mathcal U}_{M-1}},
 \label{v52:gamma-growing-factor}
\en
where the power of $\ell$ is present only if the perturbation contains
the term with $\alpha=M-1$. This is shown in
Appendix~\ref{v52:gamma-appendix}, where we also prove that the
generating functions divided by $\mathcal E_\ell$ have finite limits.
The factor is the same for the two solutions, and it cancels in the
ratio~\eqref{v52:gamma-slope-limit}.
For $\ell=Z$ it reproduces, up to a constant, the factor
$x^{-\mathcal U_{M-1}/2}$ and the sum over $\alpha$ in the exponent
of~\eqref{v52:gamma-growth}. Indeed,
by~\eqref{v52:gamma-increment}, \eqref{v52:gamma-z}
and~\eqref{v52:gamma-normalisation}, and since
$(M+1)(2d_\alpha-1)=\alpha-M+1$,
\eq
 \frac{\widehat{\mathcal U}_\alpha\,Z^{2d_\alpha-1}}{2d_\alpha-1}
 =-\frac{\mathcal U_\alpha\,x^{\alpha-M+1}}{2(\alpha-M+1)},\qquad
 \widehat{\mathcal U}_{M-1}\log Z=-\frac{\mathcal U_{M-1}}2\log x
 +\mathrm{const}.
 \label{v52:gamma-growing-check}
\en

The power series~\eqref{v52:gamma-frobenius} need no assumption on the
powers of the perturbation beyond~\eqref{v52:gamma-perturbation}. The assumption~\eqref{v52:gamma-assumption},
that is $d_\alpha<3/4$, is used only for the slope
limit~\eqref{v52:gamma-slope-limit}. In the WKB approximation it
ensures that only the first two terms of~\eqref{v52:gamma-sqrt}
contribute to the growth. In the argument above it ensures that
$\mathcal E_\ell$ changes little in the region of width $\sqrt Z$
around $\ell=Z$. Indeed, by~\eqref{v52:gamma-growing-factor} the
derivative of its exponent with respect to $\ell$ is of order
$Z^{2d_\alpha-2}$ there, so that across this region the exponent
changes by terms of order $Z^{2d_\alpha-3/2}$,
which vanish at large $Z$. If the
assumption is not satisfied, some terms of higher order grow as well,
and they must be added to the exponent of~\eqref{v52:gamma-growth}.
The factor $\mathcal E_\ell$ changes accordingly, but, as before, it is
the same for the two solutions. With this modification we expect the
slope limit, and with it the Gamma-sum representation, to hold for
every positive $M$.

To conclude, we turn the limit~\eqref{v52:gamma-slope-limit} into a
convergent series. For this purpose it is convenient to work with the logarithms of the
generating functions~\eqref{v52:gamma-generating}: the growing factor
$\mathcal E_\ell$, which is the same for $H^-_\ell$ and $H^+_\ell$, then
cancels exactly, at every $\ell$, in their difference
\eq
 \mathcal B(\ell)=\log H^{-}_\ell-\log H^{+}_\ell .
 \label{v52:gamma-log-difference}
\en
As $H^{-}_\ell$ and $H^{+}_\ell$ start with one, $\mathcal B(\ell)$ is a
power series in the couplings. By~\eqref{v52:gamma-slope-limit}, the logarithm of
$\mathfrak m/\mathfrak m_0$ is the limit of $\mathcal B(\ell)$ as
$\ell\to\infty$, Taylor coefficient by Taylor coefficient. Writing this
limit as $\mathcal B(0)$ plus the sum of the successive differences of
$\mathcal B(\ell)$, we find
\eq
 \log\frac{\mathfrak m}{\mathfrak m_0}=\mathcal B(0)
 +\sum_{\ell=1}^{\infty}\bigl[\mathcal B(\ell)-\mathcal B(\ell-1)\bigr].
 \label{v52:gamma-telescoping}
\en
For each Taylor coefficient this series converges absolutely, as shown
in Appendix~\ref{v52:gamma-appendix}, and each of its terms is a
polynomial in the Gamma sums~\eqref{v52:gamma-finite-sums}. This is the
Gamma-sum representation of the slope. For the cubic equation the
couplings are $P$ and $Q$, and~\eqref{v52:gamma-telescoping} gives the
Taylor coefficients of the logarithm of the slope in $P$ and $Q$.
Together with the value $\mathfrak m_{00}$ of the slope at $P=Q=0$,
they give the coefficients $\mathfrak m_{ij}$ needed in
Section~\ref{art:bridge:reflection-recursion}.

\subsection{Evaluating the first order by Gauss's summation formula}
\label{v52:gamma-first}

At first order the sums~\eqref{v52:gamma-finite-sums} can be
evaluated in closed form. For a single
power $\alpha$ we have $n=1$, and with $d=d_\alpha$ the sum reduces to
\eq
 H^{\pm}_\alpha(\ell)=\sum_{\ell_1=0}^{\ell}
 \frac{\Gamma(\ell_1+d)\,\Gamma(\ell_1+d\pm\nu)}
      {\Gamma(\ell_1+1)\,\Gamma(\ell_1+1\pm\nu)} .
 \label{v52:gamma-first-sum}
\en
For $d<1/2$ its terms decrease as $\ell_1^{2d-2}$, and the sum converges
as $\ell\to\infty$. To evaluate the limit, we factor out the term with
$\ell_1=0$, and write the remaining
ratios of Gamma functions in terms of the Pochhammer symbols
$(d)_{\ell_1}=\Gamma(d+\ell_1)/\Gamma(d)$, and similarly for the
others:
\eq
 H^{\pm}_\alpha(\infty)
 =\frac{\Gamma(d)\,\Gamma(d\pm\nu)}{\Gamma(1\pm\nu)}
 \sum_{\ell_1\geq0}\frac{(d)_{\ell_1}\,(d\pm\nu)_{\ell_1}}
 {(1\pm\nu)_{\ell_1}\,\ell_1!}
 =\frac{\Gamma(d)\,\Gamma(d\pm\nu)}{\Gamma(1\pm\nu)}\;
 {}_2F_1(d,d\pm\nu;1\pm\nu;1).
 \label{v52:gamma-pochhammer}
\en
The sum is the hypergeometric series at unit argument. Its value is
given by Gauss's summation formula~\cite{NISTHandbook2010}:
\eq
 {}_2F_1(d,d\pm\nu;1\pm\nu;1)
 =\frac{\Gamma(1\pm\nu)\,\Gamma(1-2d)}{\Gamma(1-d)\,\Gamma(1-d\pm\nu)} .
 \label{v52:gamma-gauss-formula}
\en
The formula holds when the third argument exceeds the sum of the first
two, here by $1-2d$. This is the same condition $d<1/2$ under which the
sum converges. Hence
\eq
 H^{\pm}_\alpha(\infty)
 =\frac{\Gamma(d)\,\Gamma(d\pm\nu)\,\Gamma(1-2d)}
       {\Gamma(1-d)\,\Gamma(1-d\pm\nu)} .
 \label{v52:gamma-gauss}
\en
At first order the ratio in~\eqref{v52:gamma-slope-limit} is
$1+\widehat{\mathcal U}_\alpha[H^{-}_\alpha(\ell)-H^{+}_\alpha(\ell)]$.
With the rescaled coupling~\eqref{v52:gamma-normalisation} we find
\eq
 \frac{1}{\mathfrak m_0}\frac{\partial\mathfrak m}{\partial \mathcal U_\alpha}
 \bigg|_{\mathcal U=0}
 =-(2M+2)^{2d-2}\,\frac{\Gamma(d)\,\Gamma(1-2d)}{\Gamma(1-d)}
 \left[\frac{\Gamma(d-\nu)}{\Gamma(1-d-\nu)}
      -\frac{\Gamma(d+\nu)}{\Gamma(1-d+\nu)}\right].
 \label{v52:gamma-first-order}
\en
This formula also holds for $1/2\leq d<1$. In this range the
sums~\eqref{v52:gamma-first-sum} for the two signs diverge separately,
but at first order the factor $\mathcal E_\ell$ is the same for both,
and $\mathcal B(\ell)$ is $\widehat{\mathcal U}_\alpha$ times the
difference of the two sums. The terms of these sums are the
ratios~\eqref{v137:gamma-ratio} with $D=d$, and by the
expansion~\eqref{v52:gamma-weight-asymptotic}, which follows from
Stirling's formula at the next order, they behave as $\ell_1^{2d-2}$ for both signs, and they differ only by
terms of order $\ell_1^{2d-3}$. The sum of their difference therefore
converges for $d<1$. The result
is an analytic function of $d$, which coincides with the right-hand
side of~\eqref{v52:gamma-first-order} for $d<1/2$; by analytic
continuation, the two agree for all $d<1$. At $d=1/2$ the pole of
$\Gamma(1-2d)$ is cancelled by the zero of the bracket.

For the cubic equation, \eqref{v52:gamma-first-order} gives the two
first-order coefficients $\mathfrak m_{10}$ and $\mathfrak m_{01}$ in
closed form, and with them the first coefficient $a_1$. At higher orders the
sums~\eqref{v52:gamma-finite-sums} are nested, and we have not
evaluated them in closed form. The series~\eqref{v52:gamma-telescoping}
can still be summed numerically, but for the cubic equation its partial
sums approach the limit only as powers of $\ell^{-1/5}$. Both points
are discussed in Section~\ref{v52:cubic-gamma}.
The numerical results of
Section~\ref{art:numerics} are therefore obtained in a different way,
from the same power series~\eqref{v52:gamma-frobenius} summed at a
finite value of $x$.

\section{The cubic equation: exact and numerical results}
\label{art:numerics}

In this section we return to the cubic equation. We begin with the
first two coefficients, which can be obtained in closed form, and
apply the Gamma-sum representation of Section~\ref{v52:analytic} to
this equation. Finally, we compute many
more coefficients numerically, by summing the power
series~\eqref{v52:gamma-frobenius} at a large but finite value of $x$,
and compare them with the TBA. The cubic
equation~\eqref{art:cubic-equation} is the special case
of~\eqref{v52:green-general} with
\eq
 M=\frac32,\qquad \mathcal U(x)=P-Qx,\qquad \nu=\frac15,\qquad
 d_0=\frac25,\qquad d_1=\frac35.
 \label{v52:cubic-parameters}
\en
The two powers of the perturbation satisfy the
condition~\eqref{v52:gamma-assumption}, $\alpha<7/4$, and $y_0$ is the
function~\eqref{art:bessel-solution}. By~\eqref{v52:green-slope0}, its
slope at the origin, which is the coefficient $\mathfrak m_{00}$ of
Section~\ref{v4:recipe:slope}, is
\eq
 \mathfrak m_{00}=-5^{3/5}\,\frac{\Gamma(4/5)}{\Gamma(1/5)}.
 \label{v52:cubic-slope0}
\en

\subsection{The first two coefficients in closed form}
\label{v4:recipe:first}
\label{v52:cubic}

At first order the Taylor coefficients of the slope are the
integrals~\eqref{art:detail-039}, which can be evaluated in closed
form. The constant $\kappa$ of~\eqref{rev:q01}, which fixes $q_{01}$, is
given by~\eqref{art:bridge-stokes-derivatives},
\eqref{art:detail-039} and~\eqref{art:bessel-solution}:
\eq
 \kappa=-\frac{\mathfrak m_{10}}{\mathfrak m_{01}}
 =\frac{\displaystyle\int_0^\infty
       xK_{1/5}(2x^{5/2}/5)^2\,dx}
       {\displaystyle\int_0^\infty
       x^2K_{1/5}(2x^{5/2}/5)^2\,dx}.
 \label{v4:kappa-ratio}
\en
With the new variable $u=2x^{5/2}/5$, both integrals take the form
\eq
 \int_0^\infty u^{\sigma-1}K_\nu(u)^2\,du
 =\frac{2^{\sigma-3}}{\Gamma(\sigma)}
   \Gamma\!\left(\frac{\sigma}{2}\right)^2
   \Gamma\!\left(\frac{\sigma}{2}+\nu\right)
   \Gamma\!\left(\frac{\sigma}{2}-\nu\right),
 \qquad \sigma>2|\nu|,
 \label{art:detail-042}
\en
with $\nu=1/5$, and with $\sigma=4/5$ and $\sigma=6/5$ respectively. This
formula follows from the Mellin--Barnes representation of the product
of two Bessel functions~\cite{NISTHandbook2010}. The extra factor
$x=(5u/2)^{2/5}$ in the denominator of~\eqref{v4:kappa-ratio} gives a
further factor $(2/5)^{2/5}$ in the ratio. By~\eqref{art:detail-042},
the ratio of the two integrals in $u$ is
\eq
 \frac{\int_0^\infty u^{-1/5}K_{1/5}(u)^2\,du}
      {\int_0^\infty u^{1/5}K_{1/5}(u)^2\,du}
 =\frac{2^{-2/5}\,\Gamma(1/5)\,\Gamma(2/5)\,\Gamma(6/5)}
       {\Gamma(3/5)\,\Gamma(4/5)^2}.
 \label{v4:kappa-gamma-ratio}
\en
Multiplying by $(2/5)^{2/5}$, and using the functional equation of the
Gamma function, we obtain
\eq
 \kappa=\frac{5^{-7/5}\,\Gamma(1/5)^2\,\Gamma(2/5)}
 {\Gamma(3/5)\,\Gamma(4/5)^2}.
 \label{art:bridge-kappa}
\en
By \eqref{rev:q01} and \eqref{art:explicit:normalisation}, the first
coefficient is therefore
\eq
 a_1=\frac{24}{5\mathcal C^{12/5}}
 \frac{5^{-7/5}\Gamma(1/5)^2\Gamma(2/5)}
      {\Gamma(3/5)\Gamma(4/5)^2}.
 \label{art:first-energy}
\en
This expression coincides with the result of first-order conformal
perturbation
theory~\cite{Zamolodchikov1990TBA,KlassenMelzer1991}, once the exact
relation between the coupling and the
mass~\cite{Zamolodchikov1995Mass} is used.

The second coefficient can also be obtained in closed form:
\eq
 a_2=\frac{5a_1^2}{48}
       \left(\log 5-2\sqrt5\,\log\varphi\right),
 \label{art:explicit:a2-finite}
\en
where $\varphi$ is the golden ratio, as in \eqref{rev:stokes-taylor}.
By \eqref{art:bridge-first-coefficients}, this result requires the
Taylor coefficients of the Stokes ratio up to third order, and hence
those of the slope up to degree three. We have evaluated them exactly,
by standard perturbation theory about the Bessel
solution~\eqref{art:bessel-solution}, and obtained~\eqref{art:explicit:a2-finite}.
The calculation is rather long, and we do not reproduce it here. The
result coincides with that of conformal perturbation theory at second
order, where $a_2$ is given by an integral of the four-point function
of the perturbing field~\cite{Cardy1985YangLee}: evaluating this
integral numerically, we find agreement to twenty-five digits. As we
shall see in Section~\ref{art:numerics:coefficients}, it is also
reproduced by the numerical solution of the cubic equation to more
than four hundred and fifty digits. For $n\geq3$ we have not been able to obtain the
coefficients in closed form from the cubic equation.

\subsection{The first coefficient from the Gamma sums}
\label{v52:cubic-gamma}

We now apply the Gamma-sum representation to the cubic equation. The
two solutions of Section~\ref{v52:gamma-growth-section} are
$\chi_{-1/5}(x;P,Q)$ and $\chi_{+1/5}(x;P,Q)$, fixed by the
conditions~\eqref{v52:gamma-initial}.
The subdominant solution is the combination
\eq
 y(x;P,Q)=\chi_{-1/5}(x;P,Q)+\mathfrak m(P,Q)\,\chi_{+1/5}(x;P,Q),
 \label{art:numerics:combination}
\en
and by~\eqref{v52:gamma-growth} the two solutions grow as~\cite{Sibuya:1984fe}
\eq
 \chi_{\pm1/5}(x;P,Q)\propto
 x^{-3/4}\exp\!\left(\frac25x^{5/2}+Q\sqrt x\right)(1+o(1)).
 \label{art:numerics:growth}
\en
The rescaled couplings and the growing
factor~\eqref{v52:gamma-growing-factor} are
\eq
 \widehat P=-5^{-6/5}P,\qquad
 \widehat Q=5^{-4/5}Q,\qquad
 \mathcal E_\ell=\exp\bigl(5\widehat Q\,\ell^{1/5}\bigr).
 \label{v52:cubic-rescaled}
\en
By~\eqref{v52:gamma-slope-limit}, the slope is the limit of the ratio of
two power series in $\widehat P$ and $\widehat Q$. Only the term $Qx$
has an increment larger than $1/2$, and the factor $\mathcal E_\ell$
reproduces the term $Q\sqrt x$ in the exponent
of~\eqref{art:numerics:growth}.

At first order, equation~\eqref{v52:gamma-first-order} with the
values~\eqref{v52:cubic-parameters}, and with $\mathcal U_0=P$ and
$\mathcal U_1=-Q$, gives the two coefficients
\begin{align}
 \frac{\mathfrak m_{10}}{\mathfrak m_{00}}
 &=-5^{-6/5}\,\frac{\Gamma(1/5)}{\Gamma(3/5)\,\Gamma(4/5)}
 \bigl[\Gamma(1/5)\Gamma(4/5)-\Gamma(2/5)\Gamma(3/5)\bigr],
 \label{v52:cubic-first-order}\\
 \frac{\mathfrak m_{01}}{\mathfrak m_{00}}
 &=5^{1/5}\,\frac{\Gamma(4/5)}{\Gamma(1/5)\,\Gamma(2/5)}
 \bigl[\Gamma(1/5)\Gamma(4/5)-\Gamma(2/5)\Gamma(3/5)\bigr].
 \label{v52:cubic-first-order-Q}
\end{align}
For the second coefficient we have used the functional equation of the
Gamma function to remove $\Gamma(-1/5)$.
The square brackets cancel in the ratio of the two
coefficients, which by~\eqref{v4:kappa-ratio} is $-\kappa$, and we
recover~\eqref{art:bridge-kappa}. The first coefficient $a_1$
in~\eqref{art:first-energy} is thus obtained from the Gamma sums alone.

At higher orders the limit~\eqref{v52:gamma-slope-limit} has to be
computed numerically. The
corrections to the limit decrease
only as powers of $\ell^{-1/5}$: at $\ell=2^{18}$ the coefficients of
degree up to three are given to four to eight digits.
Extrapolation improves this, as described in
Section~\ref{art:numerics:coefficients}, but it is much more efficient to sum the same power series at a large
but finite value of $x$.

\subsection{Computing the slope numerically with a finite endpoint}
\label{art:numerics:endpoint}

As anticipated at the end of Section~\ref{v52:cubic-gamma}, we now
replace the decay at infinity by the condition that the solution
vanishes at a finite point $x=X$. We first write the power series of
$\chi_{\pm1/5}$ in a form suited to this calculation, and then estimate
the error. For this purpose we organise them as expansions in $x$, $P$
and $Q$ at the same time:
\begin{align}
 \chi_{\pm1/5}(x;P,Q)
 &=x^{(1\pm1)/2}\sum_{i,j,\ell\ge0}
 \chi_{ij\ell}^{\pm}\,P^iQ^j x^{2i+3j+5\ell},\label{art:numerics:series}\\
 N(N\pm1)\,\chi_{ij\ell}^{\pm}
 &=\chi_{i,j,\ell-1}^{\pm}+\chi_{i,j-1,\ell}^{\pm}-\chi_{i-1,j,\ell}^{\pm},
 \qquad N=2i+3j+5\ell.
 \label{art:numerics:recurrence}
\end{align}
Here $\chi_{000}^{\pm}=1$, and a coefficient with a
negative index is zero. The integers $i$ and $j$ count the powers of
$P$ and $Q$, and $\ell$ is the number of applications of the cubic
term of the potential, as in Section~\ref{v52:gamma-series}.
Equation~\eqref{art:numerics:recurrence} is the
recurrence~\eqref{v52:gamma-recurrence}, with the terms collected
according to $i$ and $j$:
$\chi^{\pm}_{ij\ell}P^iQ^j$ is the sum of the coefficients
$\chi^{\pm}_{\ell;\alpha_1\dots\alpha_n}$ of~\eqref{v52:gamma-ansatz}
over the sequences which contain $i$ times the power $\alpha=0$ and
$j$ times the power $\alpha=1$. The
factor on its left-hand side is~\eqref{v52:gamma-power}, and the three
contributions on its right-hand side correspond to the terms $x^3$, $Qx$ and $-P$ of the potential,
which raise the power of $x$ by $5$, $3$ and $2$ respectively. For
instance,
\eq
 \chi_{100}^{\pm}=-\frac{1}{2(2\pm1)},\qquad
 \chi_{010}^{\pm}=\frac{1}{3(3\pm1)}.
 \label{v4:series-examples}
\en

Let $X$ be a positive number, and consider the solution of the cubic
equation which vanishes at the point $x=X$, instead of decaying as
$x\to+\infty$, normalised again to one at the origin.
It is then given by \eqref{art:numerics:combination}, with the slope
$\mathfrak m(P,Q)$ replaced by the derivative of this solution at the
origin, which we denote by $\mathfrak m(P,Q;X)$. Since the solution vanishes at $x=X$,
this derivative is fixed by the values of $\chi_{\pm1/5}$ at that
point:
\eq
 \mathfrak m(P,Q;X)=-\frac{\chi_{-1/5}(X;P,Q)}{\chi_{+1/5}(X;P,Q)}.
 \label{art:endpoint-slope}
\en
As $X$ grows, the condition at $X$ suppresses the growing solution
more and more strongly, and $\mathfrak m(P,Q;X)$ tends to $\mathfrak m(P,Q)$. To
estimate the error, we note that the cubic equation has no term with a
first derivative. The Wronskian of $\chi_{-1/5}$ and $\chi_{+1/5}$ is
therefore independent of $x$, and its value follows from the initial
conditions \eqref{v52:gamma-initial} at $x=0$:
\eq
 \chi_{-1/5}(x;P,Q)\,\chi_{+1/5}'(x;P,Q)
 -\chi_{-1/5}'(x;P,Q)\,\chi_{+1/5}(x;P,Q)=1
 \qquad\text{for all }x.
 \label{v4:wronskian}
\en
Differentiating \eqref{art:endpoint-slope} with respect to $X$ and
using \eqref{v4:wronskian} at $x=X$, we obtain the first relation
below. The second follows by integrating it from $X$ to infinity,
since $\mathfrak m(P,Q;X)$ tends to $\mathfrak m(P,Q)$:
\eq
 \frac{\partial}{\partial X}\,\mathfrak m(P,Q;X)=\frac1{\chi_{+1/5}(X;P,Q)^2},\qquad
 \mathfrak m(P,Q)-\mathfrak m(P,Q;X)
 =\int_X^\infty\frac{dx}{\chi_{+1/5}(x;P,Q)^2}.
 \label{art:endpoint-error}
\en
By \eqref{art:numerics:growth}, the integrand in
\eqref{art:endpoint-error} decays at large $x$ as
$\exp(-\tfrac45x^{5/2}-2Q\sqrt x)$, up to powers of $x$. For
$P$ and $Q$ in a small complex neighbourhood of the origin,
$\chi_{+1/5}$ keeps a non-zero growing component, and its growth is
uniform there.
Hence, in this neighbourhood, the error in the slope is bounded by a
constant times
\eq
 \exp\!\left(-\frac45X^{5/2}+2Q_{\rm max}\sqrt X\right),
 \label{art:endpoint-decay}
\en
where $Q_{\rm max}$ is the largest value of $|Q|$ there. By Cauchy's
estimate for the Taylor coefficients of an analytic function, the same
bound holds for each coefficient, with a constant which depends on the
order.

For fixed $i$ and $j$ the sum over $\ell$
in~\eqref{art:numerics:series} is infinite, but it converges rapidly,
because each step of the recurrence~\eqref{art:numerics:recurrence}
divides by a factor quadratic in $\ell$, so that the terms decrease
factorially. We stop it when the relative size of the new terms falls
fourteen orders of magnitude below the working precision: at $X=9$
this requires about two hundred terms, and doubling their number does
not change the results.

\subsection{Summary of the numerical procedures}
\label{v4:numerics:summary}

We now collect the steps of the calculation. All the quantities which
enter it are power series in $P$ and $Q$, or in $\lambda$ and $\mu$,
and in practice they are truncated at a maximal total degree, which we
call $\mathcal K_{\rm max}$. After each multiplication or division of
series the terms of higher degree are discarded, and the coefficients
which are kept do not depend on $\mathcal K_{\rm max}$.

\emph{Finite-endpoint procedure.} The calculation consists of five
steps.

\begin{enumerate}
\item Fix a large endpoint $X$, and sum the power
series~\eqref{art:numerics:series} of the two solutions
$\chi_{\pm1/5}$ at $x=X$, with the coefficients given by the
recurrence~\eqref{art:numerics:recurrence}.
\item Form the ratio~\eqref{art:endpoint-slope} as a truncated series
in $P$ and $Q$. This is the slope of the solution which vanishes at
$x=X$. By \eqref{art:endpoint-decay}, its coefficients differ from the
Taylor coefficients $\mathfrak m_{ij}$ of the slope by an
exponentially small amount. We neglect the difference: from now on
$\mathfrak m(P,Q;X)$ is used in place of $\mathfrak m(P,Q)$, and the
endpoint $X$ does not appear any more.
\item Apply the rotations~\eqref{art:stokes-slopes} and form the
Stokes ratio~\eqref{art:stokes-crossratio}. In $\mathfrak m^{(k)}$ the coefficient of $P^iQ^j$ is
$\omega^{k(2i+3j-1)}\mathfrak m_{ij}$, and expanding~\eqref{art:stokes-crossratio}
as a truncated series gives the Taylor coefficients $T_{ij}$.
\item Construct, up to degree $\mathcal K_{\rm max}$, the two
series~\eqref{art:bridge-support-P}--\eqref{art:bridge-support}.
Starting from $P=\lambda$ and $Q=0$, their coefficients are found in
order of increasing degree $\mathcal K=i+j$ from the
recursion~\eqref{art:bridge-recursion}.
\item Read off the coefficients $q_{n-1,n}$, and convert them into the
coefficients $a_n$ with~\eqref{art:explicit:normalisation}.
\end{enumerate}

The finite-endpoint procedure has three parameters: the truncation
degree $\mathcal K_{\rm max}$, the endpoint $X$ and the working
precision. The truncation degree only decides how many coefficients
are obtained: since $a_n$ requires the terms up to degree $2n-1$, the
first twelve coefficients are obtained with $\mathcal K_{\rm max}=23$.
The accuracy is limited by the endpoint, through~\eqref{art:endpoint-decay},
and by the working precision; both are discussed in
Section~\ref{art:numerics:coefficients}.

\emph{Procedure based on the Gamma sums.} Steps~1 and~2 give the
Taylor coefficients $\mathfrak m_{ij}$ of the slope, and the endpoint
enters only through them. Steps~3--5 are the recipe of
Section~\ref{v4:recipe}, which turns the $\mathfrak m_{ij}$ into the
coefficients $a_n$. Steps~1 and~2 can therefore be replaced by the
Gamma-sum representation~\eqref{v52:gamma-telescoping}, with the
couplings~\eqref{v52:cubic-rescaled}, and steps~3--5 remain
unchanged. Since, as we have seen in Section~\ref{v52:cubic-gamma}, the
corrections to the limit decrease slowly, we have used the
Gamma sums only up to degree three, as a test of the finite-endpoint
procedure; this test is described in
Section~\ref{art:numerics:coefficients}.

\subsection{The first twelve coefficients, compared with the TBA and with closed formulae}
\label{art:numerics:coefficients}

Table~\ref{art:coefficient-table} shows the first twelve coefficients,
computed with the finite-endpoint procedure of
Section~\ref{v4:numerics:summary},
together with the values obtained in~\cite{KlassenMelzer1991} from the
numerical solution of the TBA equation. The six coefficients available
in~\cite{KlassenMelzer1991} agree with ours within the errors quoted
there.

\begin{table}[htbp]
\centering
\begin{tabular}{@{}crr@{}}
\toprule
$n$ & Cubic ODE & TBA \cite{KlassenMelzer1991}\\
\midrule
1 & $\phantom{-}1.6984384285839376623\times10^{-1}$
  & $\phantom{-}1.6984384285839(1)\times10^{-1}$\\
2 & $-1.6304729871567986513\times10^{-3}$
  & $-1.6304729871(2)\times10^{-3}$\\
3 & $\phantom{-}5.7099303186394435872\times10^{-5}$
  & $\phantom{-}5.7099303(2)\times10^{-5}$\\
4 & $-2.5560466838836273613\times10^{-6}$
  & $-2.556045(7)\times10^{-6}$\\
5 & $\phantom{-}1.2857066782785327496\times10^{-7}$
  & $\phantom{-}1.2857(2)\times10^{-7}$\\
6 & $-6.9353733043095492828\times10^{-9}$
  & $-6.93(2)\times10^{-9}$\\
7 & $\phantom{-}3.9206862319010413869\times10^{-10}$ & ---\\
8 & $-2.2924277286344628833\times10^{-11}$ & ---\\
9 & $\phantom{-}1.3749057509429923364\times10^{-12}$ & ---\\
10 & $-8.4116496169713807374\times10^{-14}$ & ---\\
11 & $\phantom{-}5.2290437305514188670\times10^{-15}$ & ---\\
12 & $-3.2934820331193351074\times10^{-16}$ & ---\\
\bottomrule
\end{tabular}
\caption{The coefficients $a_n$ of the expansion
\eqref{art:energy-expansion}. The second column shows our results, to
twenty significant digits. The third column shows the values obtained
from the TBA in~\cite{KlassenMelzer1991}, where the model is labelled
by $A_2^{(2)}$, with the quoted error on the last digit in
parentheses. Both columns refer to the normalisation of
\eqref{art:energy-expansion}. A dash means that the coefficient is not
given in that reference.}
\label{art:coefficient-table}
\end{table}

Our values were obtained with $110$ digits of working precision, at
the endpoints $X=8$ and $X=9$. By~\eqref{art:endpoint-decay} the error
is then of order $10^{-63}$ and $10^{-84}$ respectively, and indeed the
two endpoints give the same twenty digits, which do not change when
the working precision is raised.

The third coefficient provides a test of a different kind. In
conformal perturbation theory $a_3$ is given by an integral of the
five-point function of the perturbing field, which can be reduced to
complex Selberg integrals~\cite{DotsenkoFateev1985}. This calculation
does not involve the cubic equation, and we do not reproduce it here.
It leads us to propose the following formula, which contains the
trigamma function $\psi'$:
\eq
 a_3=\frac{a_1^3}{1152}\left\{\frac{75}{4}
 \bigl(\log5-2\sqrt5\,\log\varphi\bigr)^2
 +2\left[\psi'\bigl(\tfrac15\bigr)-\psi'\bigl(\tfrac45\bigr)\right]
 -11\left[\psi'\bigl(\tfrac25\bigr)-\psi'\bigl(\tfrac35\bigr)\right]
 \right\}.
 \label{v4:a3-cft}
\en

Table~\ref{v4:exact-table} compares the three closed formulae
\eqref{art:first-energy}, \eqref{art:explicit:a2-finite} and
\eqref{v4:a3-cft} with the values obtained from the cubic equation at
the two endpoints. The agreement extends to about sixty digits at
$X=8$ and to more than eighty digits at $X=9$, in accordance with the
size of the exponential~\eqref{art:endpoint-decay}. With $X=19$ and $520$
digits of working precision, the three formulae are reproduced to more
than four hundred and fifty digits.

\begin{table}[htbp]
\centering
\begin{tabular}{@{}llcccc@{}}
\toprule
 & & \multicolumn{2}{c}{$X=8$} & \multicolumn{2}{c}{$X=9$}\\
\cmidrule(lr){3-4}\cmidrule(l){5-6}
 & closed formula & relative difference & digits & relative difference & digits\\
\midrule
$a_1$ & \eqref{art:first-energy} & $1.5\times10^{-62}$ & 62 & $4.8\times10^{-84}$ & 83\\
$a_2$ & \eqref{art:explicit:a2-finite} & $2.0\times10^{-61}$ & 61 & $7.1\times10^{-83}$ & 82\\
$a_3$ & \eqref{v4:a3-cft} & $2.4\times10^{-61}$ & 60 & $9.7\times10^{-83}$ & 81\\
\bottomrule
\end{tabular}
\caption{Comparison of the closed formulae for the first three
coefficients with the values obtained from the cubic equation at the
endpoints $X=8$ and $X=9$, with $110$ digits of working precision. For
each endpoint we give the relative difference and the number of
significant digits which agree.}
\label{v4:exact-table}
\end{table}

Finally, the Gamma sums of Section~\ref{v52:cubic-gamma} give a test
of the Taylor coefficients of the slope which does not use the
endpoint. We have computed $\mathcal B(\ell)$
of~\eqref{v52:gamma-log-difference} up to degree three in $P$ and $Q$,
for $\ell$ up to $2^{18}$, and extrapolated it to infinite $\ell$ by a
fit in powers of $\ell^{-1/5}$. The result agrees with the
finite-endpoint procedure to at least twenty-five digits, and the
values of $a_1$ and $a_2$ obtained from it agree with~\eqref{art:first-energy}
and~\eqref{art:explicit:a2-finite} to twenty-eight and twenty-five digits.

\subsection{The radius of convergence of the small-\texorpdfstring{$r$}{r} expansion}
\label{v4:radius}

The finite-endpoint procedure of Section~\ref{v4:numerics:summary}
can be pushed to
much higher orders. We have computed the first sixty coefficients,
with the endpoints $X=9$ and $X=10$, which agree to a relative accuracy better than
$10^{-80}$. Apart from its second term, the
expansion~\eqref{art:energy-expansion} is a power series in
$r^{12/5}$. The signs of its coefficients alternate, and their
ratios are accurately described by
\eq
 \frac{a_n}{a_{n-1}}=-\frac{1}{r_*^{12/5}}
 \left[1-\frac{3}{2n}+O\!\left(\frac1{n^2}\right)\right],
 \qquad r_*=2.99316426867574199661974006787\dots.
 \label{v4:ratio-law}
\en
The value of $r_*$ has been obtained with quadratic approximants built
from the sixty coefficients: the digits shown do not change when fewer
coefficients are used. The coefficients of $\bigl(1+(r/r_*)^{12/5}\bigr)^{1/2}$ in powers of
$r^{12/5}$ satisfy this relation exactly, without the terms of order
$1/n^2$, since the ratio of two consecutive binomial coefficients of
exponent $1/2$ is $(3/2-n)/n$. The coefficients $a_n$ are therefore consistent with a
square-root branch point at $r^{12/5}=-r_*^{12/5}$. A negative
value of $r^{12/5}$ corresponds to a coupling of the opposite sign, or
equivalently to a complex value of $r$ with $\arg r=\pm5\pi/12$. This
singularity is well known. It was observed with the truncated
conformal space approach~\cite{YurovZamolodchikov1990}: when the sign
of the coupling is reversed, the two lowest levels of the model on the
circle approach each other as the circumference grows, and they meet at
a critical value, beyond which they form a complex-conjugate pair. In~\cite{DoreyTateo1996Excited}
the TBA equation was continued to complex values of $r$, and the
branch point was found at $|r|\simeq2.99315$, in agreement with our
value of $r_*$.

In summary, wherever a comparison is possible, the coefficients
obtained from the cubic equation agree with the TBA and with conformal
perturbation theory. The calculation rests on the statements (I)--(III),
which are derived in the next section.

\FloatBarrier

\section{Derivation of statements (I)--(III) from the massive ODE/IM correspondence}
\label{art:bridge-main}

In this section we derive the statements (I), (II) and (III) of
Section~\ref{v4:recipe:reflection} from the massive ODE/IM
correspondence~\cite{LukyanovZamolodchikov2010,Lukyanov2011YY}. For
the last one we also need two assumptions, on the expansions at large
rapidity and on the WKB approximation, which are discussed at the end of
Section~\ref{art:bridge:energy-coefficients}. We follow the plan
outlined in the Introduction. In Section~\ref{art:bridge:field-equations}
we recall the field equation~\eqref{v74:intro-mshg} and its linear
problem, with the coordinate $\bar z$ replaced by an independent
variable $t$. In Section~\ref{art:bridge:coordinate-reduction} we set $t=0$: there
the linear problem reduces to the cubic
equation~\eqref{art:cubic-equation}, and statement~(I) follows. In
Section~\ref{art:bridge:higher-orders} we carry its solutions to the
physical slice $t=\bar z$, which gives the reflection relation,
statement~(II). In Section~\ref{art:bridge:energy-coefficients} the
large-rapidity behaviour of the Stokes ratio is compared with the TBA,
which gives statement~(III).

\subsection{The classical field and its linear problem}
\label{art:bridge:field-equations}

The massive ODE/IM correspondence
of~\cite{LukyanovZamolodchikov2010} is formulated for the sine-Gordon
model. The scaling Lee--Yang model is a reduction of this model at a
special value of its coupling~\cite{BLZ1997FiniteVolume}, and its
ground state on a circle is described by a solution $\eta(z,\bar z)$
of the modified sinh-Gordon equation~\eqref{v74:intro-mshg}. We
replace $\bar z$ by an independent variable $t$, and $p(\bar z,\lambda)$ by $p(t,\mu)$:
\eq
 \eta_{zt}=e^{2\eta}-p(z,\lambda)\,p(t,\mu)\,e^{-2\eta}.
 \label{art:bridge-field}
\en
Here $\eta=\eta(z,t)$, $p(z,\lambda)=z^3-\lambda$ as
in~\eqref{v74:intro-mshg}, and subscripts on $\eta$ denote partial
derivatives. Equation~\eqref{v74:intro-mshg} is recovered
on the \emph{physical slice} $t=\bar z$, with $\lambda$ and $\mu$ real
and equal, where $p(t,\mu)$ is the complex conjugate of $p(z,\lambda)$. Keeping
the two variables and the two parameters independent is the main
device of this section: it will allow us to study the dependence on
$z$ at a fixed value of $t$, and in particular at $t=0$.

The field is defined on the wedge $-\pi/3\leq\arg z<\pi/3$, with its
two edges identified, which is a cone. Equivalently, it can be viewed
as a function on the whole plane which is invariant under a rotation of
$z$ by $2\pi/3$, like $z^3$. On the physical slice, the ground state
corresponds to the solution on this cone which
is regular at the origin and at the zeros of $p(z,\lambda)$ and
$p(t,\mu)$, and for which the two exponential terms
in~\eqref{art:bridge-field} balance at large
distance~\cite{LukyanovZamolodchikov2010}. More precisely, away from
these zeros we can write
\eq
 \eta(z,t)=\tfrac14\log\bigl(p(z,\lambda)\,p(t,\mu)\bigr)+\delta(z,t),
 \label{art:detail-101}
\en
where $\delta(z,t)$ vanishes at infinity. To find the equation for
$\delta(z,t)$, we insert~\eqref{art:detail-101}
into~\eqref{art:bridge-field}. The logarithm does not contribute to the
left-hand side, since $p(z,\lambda)$ does not depend on $t$ and
$p(t,\mu)$ does not depend on $z$, while on the right-hand side
$e^{\pm2\eta}=\bigl(p(z,\lambda)\,p(t,\mu)\bigr)^{\pm1/2}e^{\pm2\delta}$.
We find
\eq
 \delta_{zt}=2\sqrt{p(z,\lambda)\,p(t,\mu)}\,\sinh2\delta(z,t).
 \label{v137:delta-equation}
\en
On the physical slice
$\partial_z\partial_{\bar z}$ is one quarter of the Laplacian $\Delta$,
and the linearised form of this equation is
$\Delta\delta=16|p(z,\lambda)|\,\delta$, with a potential which grows
as $16|z|^3$. Hence $\delta(z,t)$ is exponentially small at
large distance.

The physical values of the parameters are $\lambda=\mu=s^3$, where $s$ is related
to the size of the quantum system by
\eq
 r=mR=\mathcal C s^{5/2},
 \label{art:bridge-mass}
\en
and $\mathcal C$ is the constant given in
\eqref{art:explicit:normalisation}. This relation follows
from the results of~\cite{LukyanovZamolodchikov2010}, once we
take into account that the Lee--Yang particle is $\sqrt3$ times
heavier than the sine-Gordon
soliton~\cite{BLZ1997FiniteVolume}. The product $\lambda\mu=s^6$ is
proportional to $r^{12/5}$, the expansion parameter
of~\eqref{art:energy-expansion}.

Small values of $r$ correspond to small values of $\lambda$ and $\mu$.
When both parameters vanish, the problem is unchanged when $z$ is
rotated by any angle and $t$ by the opposite angle; we return to this
symmetry in Section~\ref{art:bridge:coordinate-reduction}. The solution, which
is unique~\cite{LukyanovZamolodchikov2010}, therefore depends on $z$
and $t$ only through their product, and we write it as
\eq
 \eta(z,t)=F(zt)\qquad(\lambda=\mu=0).
 \label{v145:F-definition}
\en
On the physical slice the argument is $|z|^2$. We shall expand about this
solution in powers of $\lambda$ and $\mu$. At each order the field
equation gives a linear equation for the new term, with a source built
from the lower orders. On the physical slice the linear operator is of
Schr\"odinger type, with a strictly positive potential which, as for
$\delta$, grows as $16|z|^3$. Hence the equation has a unique regular
solution, which decays as an inverse
power of $|z|$, and the expansion exists at all orders. We do not
need, and we do not claim, its convergence.

The modified sinh-Gordon equation is the compatibility condition of
two linear equations for a vector $\Psi(z,t)$ with two components,
known as a Lax pair. From here on we
follow~\cite{LukyanovZamolodchikov2010}, apart from the replacement of
$\bar z$ by $t$ and of $\lambda$ by $\mu$ in the second equation.
In~\cite{LukyanovZamolodchikov2010} these equations also contain a
spectral parameter, and we only need them at the value
where it disappears from the equations. There they read
\eq
 \begin{aligned}
 \partial_z\Psi&=\begin{pmatrix}
 -\tfrac12\eta_z&e^\eta\\
 p(z,\lambda)\,e^{-\eta}&\tfrac12\eta_z
 \end{pmatrix}\Psi\equiv\mathcal L_z\Psi,\\[4pt]
 \partial_t\Psi&=\begin{pmatrix}
 \tfrac12\eta_t&p(t,\mu)\,e^{-\eta}\\
 e^\eta&-\tfrac12\eta_t
 \end{pmatrix}\Psi\equiv\mathcal L_t\Psi.
 \end{aligned}
 \label{art:detail-002}
\en
The matrices $\mathcal L_z$ and $\mathcal L_t$ are the Lax matrices.
The two equations can be solved simultaneously if they satisfy
\eq
 \partial_t\mathcal L_z-\partial_z\mathcal L_t+\mathcal L_z\mathcal L_t-\mathcal L_t\mathcal L_z=0.
 \label{v4:compatibility}
\en
The diagonal entries of this condition reproduce the field
equation~\eqref{art:bridge-field}, while the other entries vanish
because $p(z,\lambda)$ does not depend on $t$, and $p(t,\mu)$ does not
depend on $z$.

It is convenient to replace the vector equations by scalar ones. To
do so, we write the first component of $\Psi$ in terms of a new
function $\psi$, and the first row of the $z$ equation then gives the
second component:
\eq
 \Psi_1=e^{\eta/2}\psi,\qquad
 \Psi_2=e^{-\eta/2}(\psi_z+\eta_z\psi).
 \label{art:bridge-spinor}
\en
Substituting these expressions into the second row of the $z$
equation, we find a Schr\"odinger-like equation for $\psi$:
\eq
 \psi_{zz}=V(z,t)\psi,\qquad
 V(z,t)=z^3-\lambda+\tau(z,t),\qquad
 \tau(z,t)=\eta_z^2-\eta_{zz}.
 \label{art:bridge-scalar}
\en
The cubic potential is corrected by a term $\tau$ built from the
field, with the derivatives taken at fixed $t$. For $\tau=0$ this
would be the Schr\"odinger equation with a cubic potential which
appears in the conformal
correspondence~\cite{DoreyTateo1999ODE,BLZ2001Spectral}: all the
effects of the field are contained in $\tau$. In the same way,
inserting~\eqref{art:bridge-spinor} into the first row of the $t$
equation, we find
\eq
 \psi_t=p(t,\mu)\,e^{-2\eta}\bigl(\psi_z+\eta_z\psi\bigr).
 \label{v142:t-row}
\en
This equation takes a simpler form in terms of the function
\eq
 b(z,t)=p(t,\mu)\,e^{-2\eta(z,t)}.
 \label{v137:b-function}
\en
Since $b_z=-2\eta_zb$, it becomes
\eq
 \psi_t=b\,\psi_z-\tfrac12 b_z\,\psi.
 \label{art:bridge-scalar-transport}
\en
Equation~\eqref{art:bridge-scalar}
is the starting point of the
reduction to a cubic potential. Equation
\eqref{art:bridge-scalar-transport} tells us how its solutions depend
on $t$, and it will be needed to carry the solutions found at $t=0$ to
the physical slice.

\subsection{Reduction to the cubic equation: statement (I)}
\label{art:bridge:coordinate-reduction}

The potential of the Schr\"odinger equation~\eqref{art:bridge-scalar}
depends on the field through $\tau$, which is not known in closed
form. It is therefore surprising that, at $t=0$ and order by order in
$\lambda$ and $\mu$, this equation can be reduced exactly to the cubic
equation~\eqref{art:cubic-equation}, with suitable $P$ and $Q$. This
reduction is the subject of the present section, and it proceeds in
three steps. First, the rotation symmetry of the problem shows that at
$t=0$ the correction to the cubic potential is, at each order in
$\lambda$ and $\mu$, a polynomial in $z$ (\emph{Rotation symmetry},
\emph{The slice $t=0$}). Then a change of variable gives an exact
relation between the two potentials, which we solve order by order in
$\hbar^2$ (\emph{The change of variable}, \emph{Expansion in
$\hbar^2$}). Finally, a grading fixes which powers of $\lambda$ and
$\mu$ can appear in $P$ and $Q$, and this is statement~(I)
(\emph{Grading}).

\emph{Rotation symmetry.} The field equation and the boundary conditions are
unchanged by the rotation
\eq
 (z,t,\lambda,\mu)\longmapsto
 (uz,\,t/u,\,u^3\lambda,\,\mu/u^3),
 \label{v4:rotation}
\en
where $u$ is any complex number of unit modulus. Indeed, $p(z,\lambda)$ and
$p(t,\mu)$ acquire opposite phases, and their product is invariant. Since the ground-state solution is
unique~\cite{LukyanovZamolodchikov2010}, it has the same
symmetry, and this restricts the form of its expansion in powers of
$\lambda$ and $\mu$, which we write as
\eq
 \eta=\sum_{i,j\geq0}\eta_{ij}(z,t)\,\lambda^i\mu^j .
 \label{v141:field-expansion}
\en
Under the rotation the monomial $\lambda^i\mu^j$ acquires the phase $u^{3(i-j)}$, which must
be compensated by its coefficient $\eta_{ij}$. On the physical slice,
where $t/u$ is equal to $\bar u\,\bar z$, the coefficient
$\eta_{ij}(z,\bar z)$ must therefore satisfy
\eq
 \eta_{ij}\bigl(uz,\bar u\,\bar z\bigr)
 =u^{3(j-i)}\,\eta_{ij}(z,\bar z).
 \label{v4:coefficient-phase}
\en
A function which is regular at the origin and has this property is a
power of $z$ or of $\bar z$, times a function of $|z|^2$:
\eq
 \eta_{ij}(z,\bar z)=
 \begin{cases}z^{3(j-i)}\,F_{ij}(|z|^2),&j\ge i,\\[2pt]
 \bar z^{\,3(i-j)}\,F_{ij}(|z|^2),&j<i.
 \end{cases}
 \label{v4:field-covariance}
\en
Here $F_{00}$ is the function $F$ of~\eqref{v145:F-definition}. When $\bar z$ is
replaced by $t$, the argument $|z|^2$ becomes the product $zt$. We
shall only need real and non-negative values of this product, for
which the functions $F_{ij}$ are defined.

\emph{The slice $t=0$.} The reduction is simplest on this slice,
which is not the physical one; we shall return to the latter in
Section~\ref{art:bridge:higher-orders}. Here the terms with $j<i$
vanish, since they contain the factor $t^{3(i-j)}$, and
\eqref{v4:field-covariance} reduces to
\eq
 \eta_{ij}(z,0)=
 \begin{cases}c_{ij}\,z^{3(j-i)},&j\ge i,\\0,&j<i,
 \end{cases}
 \qquad c_{ij}=F_{ij}(0).
 \label{art:bridge-field-grading}
\en
The constants $c_{ij}$ are the values at the origin of the
functions which describe the field on the physical slice.
By~\eqref{art:bridge-field-grading}, each coefficient of the expansion
of $\tau(z,0)$ in powers of
$\lambda$ and $\mu$ is a polynomial in $z$. Indeed,
the terms with $j=i$ are constant and do not contribute to $\tau$,
while for $j>i$ the power of $z$ is at least three, and the two
derivatives in the definition of $\tau$ leave non-negative powers.
For instance, up to terms of order $\mu^3$ the field and the function
$\tau$ are
\begin{align}
 \eta(z,0)&=c_{00}+c_{11}\,\lambda\mu+c_{01}\,\mu z^3
 +\bigl(c_{22}\,\lambda^2+c_{12}\,\lambda z^3+c_{02}\,z^6\bigr)\mu^2+\cdots,
 \label{v4:eta-example}\\
 \tau(z,0)&=-6c_{01}\,\mu z
 +\bigl[\bigl(9c_{01}^2-30c_{02}\bigr)z^4-6c_{12}\,\lambda z\bigr]\mu^2
 +\cdots.
 \label{v4:tau-example}
\end{align}

Hence the potential of \eqref{art:bridge-scalar} at $t=0$ is the
cubic potential plus a polynomial correction. At $\mu=0$ only the
constant $c_{00}$ survives in~\eqref{art:bridge-field-grading}, so that
the correction vanishes. At first order in $\mu$ it is linear in $z$:
up to this order the equation already has the form
\eqref{art:cubic-equation}. The higher powers of $z$, which first
appear at order $\mu^2$, do not have this form: to reduce the equation
to the cubic equation~\eqref{art:cubic-equation}, whose potential
contains only $z^3$, a linear and a constant term, they must be
removed. We now show that this can be done by a change of the
variable $z$.

\emph{The change of variable.} The transformation will act
linearly on the solutions. Provided it maps subdominant solutions to
subdominant solutions, which we show in
Section~\ref{art:bridge:higher-orders}, it therefore leaves the Stokes
ratio unchanged, since, by its definition~\eqref{art:stokes-crossratio},
the Stokes ratio is a cross-ratio of subdominant solutions. This is why the
reduction to the cubic equation determines the Stokes ratio of the
massive problem. It is useful to introduce a formal
parameter $\hbar$, which will be set to one at the end, to keep track
of the origin of the various terms. As in a semiclassical expansion, it
counts the derivatives with respect to $z$: a factor $\hbar^2$ is
attached to the second derivative of $\psi$, and to the function
$\tau$, which contains two derivatives of the field. The starting point is
therefore the Schr\"odinger equation~\eqref{art:bridge-scalar} at
$t=0$, written as
\eq
 -\hbar^2\psi_{zz}
 +\bigl(z^3-\lambda+\hbar^2\tau(z,0)\bigr)\psi=0,
 \label{art:detail-008}
\en
and we look for a new coordinate $x=f(z)$ in which it
becomes~\cite{Olver1974,KawaiTakei2005}
\eq
 -\hbar^2y_{xx}+\bigl(x^3+Q_\hbar x-P_\hbar\bigr)y=0.
 \label{v4:cubic-hbar}
\en
Here $P_\hbar$ and $Q_\hbar$ must not depend on $z$: they are functions
of $\lambda$, $\mu$ and $\hbar$ only. A change of the independent
variable alone would produce a term with the first derivative of $y$,
and this term is removed by rescaling the solution at the same time.
For a function of the form $\psi=g(z)\,y(f(z))$ we have
\eq
 \psi_{zz}
 =g f_z^2y_{xx}
  +\bigl(2g_zf_z+gf_{zz}\bigr)y_x
  +g_{zz}y.
 \label{v4:liouville}
\en
The choice $g=f_z^{-1/2}$ cancels the coefficient of $y_x$, so that
\eq
 \psi(z)=f_z^{-1/2}y\bigl(f(z)\bigr),
 \label{art:detail-010}
\en
and the last term of \eqref{v4:liouville} is then proportional to the
Schwarzian derivative of the change of coordinate:
\eq
 \frac{g_{zz}}{g}=-\frac12\{f,z\},\qquad
 \{f,z\}=\frac{f'''}{f'}-\frac32\left(\frac{f''}{f'}\right)^2.
 \label{art:bridge-schwarzian}
\en
Here primes denote derivatives with respect to $z$. Inserting
\eqref{v4:liouville} into \eqref{art:detail-008}, and using
\eqref{v4:cubic-hbar} for $y_{xx}$, we find that the two potentials
must be related by
\eq
 z^3-\lambda+\hbar^2\tau(z,0)
 =f_z^2\bigl(f^3+Q_\hbar f-P_\hbar\bigr)
       -\frac{\hbar^2}{2}\{f,z\}.
 \label{art:bridge-normalform}
\en

\emph{Expansion in $\hbar^2$.} The relation \eqref{art:bridge-normalform}
is non-linear in $f$, but it can be solved order by order in $\hbar^2$.
Since the term to be removed is $\hbar^2\tau$, we write
\eq
 f=z+\sum_{L\geq1}\hbar^{2L}f^{(L)},\qquad
 P_\hbar=\lambda+\sum_{L\geq1}\hbar^{2L}P^{(L)},\qquad
 Q_\hbar=\sum_{L\geq1}\hbar^{2L}Q^{(L)}.
 \label{art:detail-023}
\en
Consider the coefficient of $\hbar^{2L}$ in
\eqref{art:bridge-normalform}. At this order the new unknowns
$f^{(L)}$, $P^{(L)}$ and $Q^{(L)}$ appear only linearly, and only
through the first term on the right-hand side: their products with the
other corrections are of higher order in $\hbar^2$, and so is their
contribution to the Schwarzian derivative, which carries an additional
factor $\hbar^2$. To expand the first term to linear order in the
corrections, we use
\eq
 f^3=z^3+3z^2\hbar^{2L}f^{(L)}+\cdots,\qquad
 f_z^2=1+2\hbar^{2L}f^{(L)\prime}+\cdots,
 \label{v142:f-expansions}
\en
where the dots stand for terms which only involve the lower orders, or
which are of higher order in $\hbar^2$. The new unknowns then enter
through the combination
\eq
 \mathcal Df^{(L)}+Q^{(L)}z-P^{(L)},
 \label{art:bridge-coordinate-operator}
\en
where $\mathcal D$ is the linear differential operator which acts on a
function $v(z)$ as
\eq
 \mathcal Dv=3z^2v+2(z^3-\lambda)v'.
 \label{art:bridge-D-operator}
\en
Its first term comes from the variation of the cubic term $f^3$, and
its second from the variation of the prefactor $f_z^2$, multiplied by
$z^3-\lambda$. All the other terms of order $\hbar^{2L}$ only involve
the lower orders. We move them to the left-hand side, and collect them
in the function
\eq
 W^{(L)}=[\hbar^{2L}]\Bigl(z^3-\lambda+\hbar^2\tau(z,0)
 -f_z^2\bigl(f^3+Q_\hbar f-P_\hbar\bigr)+\frac{\hbar^2}{2}\{f,z\}\Bigr)
 \Big|_{f^{(L)}=P^{(L)}=Q^{(L)}=0},
 \label{v137:W-function}
\en
where, as in Section~\ref{art:bridge:reflection-recursion}, the symbol
$[\hbar^{2L}]$ denotes the coefficient of $\hbar^{2L}$. At each order we
then have to solve
\eq
 \mathcal Df^{(L)}+Q^{(L)}z-P^{(L)}=W^{(L)}.
 \label{art:bridge-polynomial-division}
\en
At first order $W^{(1)}=\tau(z,0)$, and for $L\geq2$ the function
$W^{(L)}$ is built from the lower orders.

Equation~\eqref{art:bridge-polynomial-division} is easily solved,
because of the way in which $\mathcal D$ acts on a monomial:
\eq
 \mathcal Dz^n=(2n+3)z^{n+2}-2n\lambda z^{n-1}.
 \label{art:detail-016}
\en
The highest power is $z^{n+2}$, and its coefficient never vanishes.
If $W^{(L)}$ is a polynomial in $z$, its powers can therefore be
removed one at a time, starting from the highest, by a polynomial
$f^{(L)}$, until only a linear and a constant term are left. These
give $Q^{(L)}$ and $P^{(L)}$. For example, \eqref{art:detail-016} with
$n=2$ gives
\eq
 z^4=\mathcal D\Bigl(\frac{z^2}7\Bigr)+\frac{4\lambda}7\,z,
 \label{v4:division-example}
\en
so that a quartic term is removed at the price of a linear one. The
solution is unique. Indeed, the difference of two solutions would be a
polynomial $v$ for which $\mathcal Dv$ has degree one at most, while for
a non-zero polynomial $v$ the degree of $\mathcal Dv$ is at least two.
Since $\tau(z,0)$ is a polynomial in $z$ at each
order in $\lambda$ and $\mu$, the same is true of all the functions
$W^{(L)}$ and $f^{(L)}$, and the construction can be carried out at
all orders.

\emph{An example.} At first order in $\hbar^2$ the
relation~\eqref{art:bridge-polynomial-division} reads
\eq
 \tau(z,0)=\mathcal Df^{(1)}+Q^{(1)}z-P^{(1)}.
 \label{v4:first-order-normalform}
\en
We use the terms \eqref{v4:tau-example} to illustrate it. At order
$\mu$ the correction is linear in $z$: no change of coordinate is
needed, and the correction contributes to $Q^{(1)}$. At order $\mu^2$
the quartic term is removed by means of \eqref{v4:division-example}.
This requires a function $f^{(1)}$ proportional to $z^2$, and it
produces a new linear term, which adds to the one already present. No
constant terms appear, and we find
\eq
 Q^{(1)}=-6c_{01}\,\mu
 +\lambda\left[-6c_{12}+\frac47\bigl(9c_{01}^2-30c_{02}\bigr)\right]\mu^2
 +\cdots.
 \label{v4:q2-example}
\en
\emph{Grading.} The powers of $\lambda$ and $\mu$ which appear in
$P_\hbar$ and $Q_\hbar$ are restricted by a grading. We assign the
weights $1$, $3$, $-3$ and $5$ to $z$, $\lambda$, $\mu$ and $\hbar^2$
respectively. The weight of a product is the sum of the weights of its
factors, and each derivative with respect to $z$ lowers the weight by
one. The weights of $z$, $\lambda$ and $\mu$ are the powers of $u$ in
the rotation~\eqref{v4:rotation}, and that of $\hbar^2$ is fixed by
requiring that the two terms $\hbar^2\psi_{zz}$ and $z^3\psi$
of~\eqref{art:detail-008} have the same weight.
By~\eqref{art:bridge-field-grading}, every term
$c_{ij}\,z^{3(j-i)}\lambda^i\mu^j$ of the expansion of the field has
weight zero. Hence $\tau$ has weight $-2$, and every term
of the potential in \eqref{art:detail-008} has weight $3$. The
relation~\eqref{art:bridge-normalform} respects the grading if $f$ has
weight $1$, $P_\hbar$ has weight $3$ and $Q_\hbar$ has weight $2$. A
term proportional to $(\hbar^2)^L\lambda^i\mu^j$, with $L\geq1$,
can therefore appear only if
\eq
 5L+3(i-j)=3\quad\text{in } P_\hbar,\qquad
 5L+3(i-j)=2\quad\text{in } Q_\hbar.
 \label{v4:weights}
\en
In the first case $L$ must be a multiple of three, and in the second it
must be one plus a multiple of three. Correspondingly, $j-i$ is
positive, since $L\geq1$, and it is equal to $4$ modulo $5$ in $P_\hbar$
and to $1$ modulo $5$ in $Q_\hbar$, and
setting $\hbar$ to one we find that $P$ and $Q$ have the form
\eqref{art:bridge-support-P}--\eqref{art:bridge-support}. For example,
the first correction to $P$, the term $p_{04}\mu^4$
of~\eqref{v4:first-terms}, is of order $\hbar^6$. The grading also
shows that each monomial appears at a single order in $\hbar^2$. In
particular, the monomials $\lambda^{n-1}\mu^n$, for which $j-i=1$, can
appear in $Q_\hbar$ only at first order in $\hbar^2$: their
coefficients are entirely contained in $Q^{(1)}$, even when $\hbar$ is
set to one. This completes the proof of statement~(I).

As a consequence, by~\eqref{v4:q2-example}, $q_{01}=-6c_{01}$ and
$q_{12}$ is the expression in square brackets. The coefficients of $P$
and $Q$ are thus combinations of the constants $c_{ij}$, which are
fixed by the non-linear field equation and are not known in closed
form. Fortunately they are not needed: the reflection relation, proved
in Section~\ref{art:bridge:higher-orders}, determines $P$ and $Q$
without any reference to the field. For instance, \eqref{rev:q01}
implies that $c_{01}$ is equal to $-\kappa/6$.

\subsection{The physical slice and the reflection relation: statement (II)}
\label{art:bridge:higher-orders}

The cubic equation has been obtained at $t=0$, while the boundary
conditions are imposed on the physical slice. In this section we close
this gap, in three steps. We first show that the solutions $g\,y(f)$
found at $t=0$ can be carried to the physical slice, where they still
solve both linear equations, with the same $P$ and $Q$
(\emph{Transport to the physical slice}, \emph{The $z$ equation for
all $t$}). We then show that they decay when $y$ decays
(\emph{Subdominant solutions}). Finally, the symmetry between the two
coordinates gives the reflection relation (\emph{The reflection
relation}).

\emph{Transport to the physical slice.} Here $P$ and $Q$
are kept fixed, and only the coordinate $f$ depends on $t$. We set
$\hbar=1$ and extend $f$ to non-zero values of $t$ by solving
\eq
 f_t=b f_z,
 \label{art:detail-031}
\en
with the function found above as initial condition at $t=0$.
Differentiating~\eqref{art:detail-031} with respect to $z$, we find
that $g=f_z^{-1/2}$ satisfies
\eq
 g_t=b g_z-\frac12b_z g.
 \label{v145:g-transport}
\en
For any solution $y$ of the cubic equation, which does not depend on
$t$, this relation and~\eqref{art:detail-031} then give
\eq
 \partial_t\bigl(g\,y(f)\bigr)
 =b\,\partial_z\bigl(g\,y(f)\bigr)
  -\frac12b_z\,g\,y(f).
 \label{v4:solution-transport}
\en
The function $g\,y(f)$ therefore solves the second scalar
equation~\eqref{art:bridge-scalar-transport} for all $t$, and the
first one~\eqref{art:bridge-scalar} at $t=0$, by the construction of
Section~\ref{art:bridge:coordinate-reduction}.

\emph{The $z$ equation for all $t$.} The function $g\,y(f)$ solves the
first equation~\eqref{art:bridge-scalar} for all $t$ as well. To prove
it, we first show that the potential
$V$ of~\eqref{art:bridge-scalar} obeys
\eq
 V_t=bV_z+2b_zV-\tfrac12b_{zzz}.
 \label{v4:compatibility-scalar}
\en
Its first term $z^3-\lambda$ does not depend on $t$, so that the
left-hand side is $\tau_t$. On the right-hand side we separate the
terms which contain $p=p(z,\lambda)$ from those which contain $\tau$,
and it is enough to check that
\eq
 \tau_t=p_zb+2p\,b_z,\qquad
 b\tau_z+2b_z\tau-\tfrac12b_{zzz}=0.
 \label{v137:potential-check}
\en
For the first relation, we differentiate $\tau$ with respect to $t$ and
use the field equation~\eqref{art:bridge-field} and the relation
$b_z=-2\eta_zb$: the terms with $e^{2\eta}$ cancel, and the others give
$p_zb+2p\,b_z$. For the second, we express $b_{zz}$ and $b_{zzz}$
through the derivatives of $\eta$ by the same relation, and find
\eq
 b\tau_z+2b_z\tau=\tfrac12b_{zzz}
 =\bigl(6\eta_z\eta_{zz}-4\eta_z^3-\eta_{zzz}\bigr)\,b .
 \label{v142:b-derivatives}
\en

Now let $\psi$ be any solution of~\eqref{art:bridge-scalar-transport}.
In the derivative of $\psi_{zz}-V\psi$ with respect to $t$, we
use~\eqref{art:bridge-scalar-transport} for $\psi_t$
and~\eqref{v4:compatibility-scalar} for $V_t$. The terms which contain
$b_{zz}$ and $b_{zzz}$ cancel, and the remaining ones combine into
\eq
 \partial_t\bigl(\psi_{zz}-V\psi\bigr)
 =\Bigl(b\,\partial_z+\tfrac32b_z\Bigr)\bigl(\psi_{zz}-V\psi\bigr).
 \label{v137:transport-schrodinger}
\en
For $\psi=g\,y(f)$ the combination $\psi_{zz}-V\psi$ vanishes at
$t=0$, and~\eqref{v137:transport-schrodinger} keeps it zero up to the
physical slice.

\emph{Subdominant solutions.} As for the cubic equation in
Section~\ref{v4:recipe:slope}, in each sector the linear problem has
only one subdominant solution, up to its normalisation, and every
solution which is not proportional to it grows
exponentially~\cite{LukyanovZamolodchikov2010}. It is therefore
enough to show that $g\,y(f)$ decays on the physical slice when $y$
decays at large positive $x$. At zero parameters this follows from two
bounds, proved in Appendix~\ref{v4:app-decay}: on the ray $z=t=\rho$
the new coordinate is at least $\rho$, and $g$ lies between $1$ and
$e^{3/10}$. Since $y$ is then the function~\eqref{art:bessel-solution}, which is
positive and decreasing, $g\,y(f)$ is smaller than
$e^{3/10}y(\rho)$, and it decays exponentially. At higher orders the
corrections to $g\,y(f)$ also decay, up to powers of $\rho$, as shown
in Appendix~\ref{v4:app-decay}. So do those of the subdominant
solution, whose WKB asymptotics depend analytically on $\lambda$ and
$\mu$. Order by order, the difference between $g\,y(f)$ and the
subdominant solution satisfies the linear problem at zero parameters, since the lower
orders agree, and it does not grow. Hence it is proportional to the
subdominant solution, and it can be absorbed into its normalisation.
The same argument applies to the rotated
solutions~\eqref{art:detail-035}, which decay along the rays
$\arg x=2\pi k/5$. On the physical slice these correspond to the rays
$(z,t)=(\omega^k\rho,\omega^{-k}\rho)$, and the bounds of
Appendix~\ref{v4:app-decay} hold there after a rotation of the two
coordinates in opposite directions.

\emph{The reflection relation.} As anticipated in
Section~\ref{art:bridge:coordinate-reduction}, the map which sends a
solution $y$ of the cubic equation to the solution $g\,y(f)$ of the
linear problem is linear and invertible, and we have just shown that
it sends subdominant solutions to subdominant solutions. Hence the
Stokes ratio $T(P,Q)$ is the cross-ratio of the four subdominant solutions of the
linear problem: this is the sense in which the cubic equation replaces
the massive linear problem at small $r$. Now the field
equation~\eqref{art:bridge-field} and its boundary conditions are
invariant under the exchange of $z$ with $t$ and of $\lambda$ with
$\mu$. This swaps the two linear equations~\eqref{art:detail-002},
and on the physical rays $(z,t)=(\omega^k\rho,\omega^{-k}\rho)$ it
maps the sector $k$ to the sector $-k$. In~\eqref{art:stokes-crossratio}
this relabelling interchanges $1$ with $4$ and $2$ with $3$, and it
leaves the cross-ratio unchanged. Hence
$T\bigl(P(\lambda,\mu),Q(\lambda,\mu)\bigr)$ is symmetric under the
exchange of $\lambda$ and $\mu$. This is the reflection
relation~\eqref{art:bridge-reflection}, and it proves statement~(II).

\subsection{The energy from the large-rapidity limit: statement (III)}
\label{art:bridge:energy-coefficients}

We finally derive statement~(III). The idea is to separate $\lambda$
and $\mu$, keeping their product fixed, and to compare two
descriptions of the Stokes ratio at large $\lambda$: the TBA equation,
which contains the energy, and the WKB approximation of the cubic
equation, which contains the coefficients of $Q$. On the physical slice
both parameters are equal to $s^3$. We move them apart by a boost of
rapidity $\theta$:
\eq
 \lambda=s^3e^{6\theta/5},\qquad \mu=s^3e^{-6\theta/5}.
 \label{v90:boost}
\en
In Section~\ref{art:bridge:field-equations} we have used the linear
problem of~\cite{LukyanovZamolodchikov2010} at the value of its
spectral parameter where it disappears from the equations, which
corresponds to $\theta=0$. A different value of the spectral parameter
can be absorbed into a rescaling of $z$ and $t$ in opposite
directions, together with a diagonal transformation of $\Psi$, and
this rescaling acts on $\lambda$ and $\mu$ as~\eqref{v90:boost}.
The product $\lambda\mu=s^6$ does not depend on $\theta$, and the
exchange of $\lambda$ and $\mu$ becomes $\theta\to-\theta$. The
factor $6/5$ is chosen so that $\theta$ is the rapidity of the
ground-state TBA
equation~\cite{Zamolodchikov1990TBA,LukyanovZamolodchikov2010}:
as a function of $\theta$, the Stokes ratio
$T\bigl(P(\lambda,\mu),Q(\lambda,\mu)\bigr)$ is the function
$e^{\epsilon(\theta)}$ of this equation, at the value of $r$ given
by~\eqref{art:bridge-mass}:
\begin{align}
 \epsilon(\theta)&=r\cosh\theta-\int_{-\infty}^{\infty}
 \Phi(\theta-\theta')\,\log\bigl(1+e^{-\epsilon(\theta')}\bigr)\,d\theta',\qquad
 \Phi(\theta)=-\frac{2\sqrt3}{\pi}\,\frac{\cosh\theta}{1+2\cosh2\theta},
 \label{v90:tba}\\
 RE(R)&=-\frac{r}{2\pi}\int_{-\infty}^{\infty}\cosh\theta\,
 \log\bigl(1+e^{-\epsilon(\theta)}\bigr)\,d\theta.
 \label{v90:tba-energy}
\end{align}
By~\eqref{art:bridge-mass},
$\lambda$ and $\mu$ are proportional to $(re^{\theta})^{6/5}$ and
$(re^{-\theta})^{6/5}$. These are the variables in which the
Y-functions of the TBA, here $e^{\epsilon}$, were conjectured
in~\cite{DoreyTateo1998Excited} to have a double power series
expansion. Statements (I) and (II) give this
expansion explicitly for the ground state, order by order, and in this
language the reflection relation~\eqref{art:bridge-reflection} is the
symmetry of $\epsilon$ under $\theta\to-\theta$.

At large $\theta$ the kernel $\Phi(\theta-\theta')$ behaves as
$-(\sqrt3/\pi)e^{\theta'-\theta}$. In the resulting integral the
factor $e^{\theta'}$ can be replaced by $\cosh\theta'$, since
$\epsilon$ is even by the reflection relation. Hence
\eq
\begin{split}
 \epsilon(\theta)&=\frac r2\,e^{\theta}
 +\Bigl[\frac r2+\frac{\sqrt3}{\pi}\int_{-\infty}^{\infty}
 \cosh\theta'\,\log\bigl(1+e^{-\epsilon(\theta')}\bigr)\,d\theta'\Bigr]e^{-\theta}+\cdots\\
 &=\frac r2\,e^{\theta}
 +\Bigl[\frac r2-\frac{2\sqrt3\,RE}{r}\Bigr]e^{-\theta}+\cdots,
\end{split}
 \label{v92:eps-kernel}
\en
where we have used~\eqref{v90:tba-energy}, and the dots stand for terms
which decrease faster than $e^{-\theta}$. When the
expansion~\eqref{art:energy-expansion-energy} is inserted, the term
$r/2$ in the bracket is cancelled by the contribution of the bulk
term, proportional to $r^2$, and we find
\eq
 \epsilon(\theta)=\frac r2\,e^{\theta}
 +\frac{2\sqrt3}{r}\Bigl[\frac{\pi}{15}-\sum_{n\geq1}e_nr^{12n/5}\Bigr]
 e^{-\theta}+\cdots.
 \label{v90:eps-asym}
\en

On the side of the cubic equation, at large $\theta$ the parameter
$\lambda$ grows and $\mu$ decreases, while their product stays fixed.
By statement~(I), apart from the first term of $P$, the difference
$j-i$ is at least $4$ in $P$, and equal to $1$ or at least $6$ in $Q$.
Writing
$\lambda^i\mu^j=s^{6i}\mu^{j-i}$, we therefore find
\eq
 P=\lambda+O(\mu^4),\qquad
 Q=\mu\sum_{n\geq1}q_{n-1,n}\,s^{6(n-1)}+O(\mu^6).
 \label{v90:PQ-small-mu}
\en
Note that the coefficients $q_{n-1,n}$ which enter statement~(III) are
precisely those of the term linear in $\mu$. Expanding to first order
in $Q$ we find
\eq
 \log T(P,Q)=\log T(\lambda,0)+Q\,\partial_Q\log T(\lambda,0)+O(\mu^2),
 \label{v92:first-order-Q}
\en
where $T(\lambda,0)$ and its derivative are evaluated at $P=\lambda$
and $Q=0$. At large $\lambda$ both functions are given by the WKB
approximation, in terms of the two basic periods of the cubic
potential~\cite{AshokDowningKarimiSudhakarTateo2026,AshokPrimiTateo2026}
\eq
 A=\oint\sqrt{x^3-1}\,dx=\frac{\sqrt3\,\Gamma(1/3)\Gamma(1/6)}{5\sqrt\pi},
 \qquad
 B=\oint\frac{x\,dx}{\sqrt{x^3-1}}=\frac{8\pi^{3/2}}{\Gamma(1/3)\Gamma(1/6)},
 \label{v90:wkb-constants}
\en
where both integrals are taken along the cycle which encircles the two
complex zeros of $x^3-1$, with the orientation and the branch of the
square root for which both are positive. Then
\eq
 \log T(\lambda,0)=A\lambda^{5/6}+\frac{B}{24}\,\lambda^{-5/6}+\cdots,\qquad
 \partial_Q\log T(\lambda,0)=\frac B2\,\lambda^{1/6}+\cdots.
 \label{v90:wkb}
\en
The first term is the classical period~\cite{DoreyTateo1999ODE}, the
second is the first quantum
period~\cite{AshokDowningKarimiSudhakarTateo2026}, and the third is the
derivative of the classical period with respect to $Q$. The powers of
$\lambda$ follow by replacing $x$ with $\lambda^{1/3}x$, which turns
$x^3-\lambda$ into $\lambda(x^3-1)$.

Since $\log T=\epsilon$, the expansion given
by~\eqref{v92:first-order-Q} and~\eqref{v90:wkb} must be equal
to~\eqref{v90:eps-asym}. By~\eqref{v90:boost}, the leading term of
this expansion is proportional to $e^{\theta}$, and the next two to
$e^{-\theta}$, while the terms of order $\mu^2$ and the corrections to
$P$ decrease faster. By~\eqref{art:bridge-mass}, the terms in
$e^{\theta}$ agree, since $\mathcal C=2A$ by the functional equation and
Euler's reflection formula of the Gamma function. Comparing the terms
in $e^{-\theta}$, with $\lambda$ and $\mu$ expressed through $s$ and
$\theta$, and using again~\eqref{art:bridge-mass}, we find
\eq
 \frac{2\sqrt3}{\mathcal C}\Bigl[\frac{\pi}{15\,s^{5/2}}
 -\sum_{n\geq1}e_n\,\mathcal C^{12n/5}s^{6n-5/2}\Bigr]
 =\frac{B}{24\,s^{5/2}}+\frac B2\sum_{n\geq1}q_{n-1,n}\,s^{6n-5/2}.
 \label{v90:matching}
\en
The terms in $s^{-5/2}$ coincide, since $\mathcal C=2A$ and
$AB=8\sqrt3\,\pi/5$, while the other powers of $s$, with the same two
relations, give the coefficients of the energy:
\eq
 e_n=-\frac{4\pi}{5\,\mathcal C^{12n/5}}\,q_{n-1,n},\qquad n\geq1.
 \label{v90:energy-final}
\en
Multiplying by $-6/\pi$, as in \eqref{rev:an-en}, we obtain
\eqref{art:explicit:normalisation}, which is statement~(III).

This derivation rests on two assumptions. The first
concerns the expansions~\eqref{v90:PQ-small-mu}. Statements~(I)
and~(II) give $P$ and $Q$ order by order near $\lambda=\mu=0$, while
along the boost~\eqref{v90:boost} the parameter $\lambda$ grows.
In~\eqref{v90:PQ-small-mu} the terms have been grouped at fixed
$\lambda\mu=s^6$, and we have assumed that the resulting series in
$s^6$ and $\mu$ still give $P$ and $Q$, and with them the Stokes ratio
of the massive problem, along~\eqref{v90:boost}. The second concerns
the WKB approximation. In~\eqref{v92:first-order-Q}
and~\eqref{v90:wkb} we have first
expanded in $Q$ at fixed $P$, and then taken $P$ large.
Along~\eqref{v90:boost} the two limits are taken together, and the
argument assumes that they can be exchanged. The ratio $Q/P^{2/3}$,
which measures the relative size of the term $Qx$ in the potential near the turning
points, decreases as $e^{-2\theta}$. Since the turning points remain
distinct as it tends to zero, we expect the WKB series to be uniform
in this ratio.

This completes the derivation of the three statements on which the
recipe of Section~\ref{v4:recipe} is based: the first two hold order
by order, while the third relies on these two assumptions.

\section{Conclusions}
\label{art:conclusions}

In this paper we have shown that the ultraviolet coefficients of the
scaling Lee--Yang model can be computed from a single ordinary
differential equation. Indeed, at small $r$ the massive ODE/IM
correspondence reduces, order by order, to the cubic equation, and its
coefficients $P$ and $Q$ are the only place where the solution of the
modified sinh-Gordon equation enters. Their expansions have a simple
form, fixed by a grading, and a symmetry, the reflection relation,
then determines them without solving the field equation. Of the
construction of~\cite{LukyanovZamolodchikov2010,Lukyanov2011YY} we
have used only the field equation and the linear problem, and the
energy has been read off from the large-rapidity limit of the Stokes
ratio: everything else follows from the cubic equation. In this sense the deformation of the conformal potential
takes the place of conformal perturbation theory: the integrals of correlation functions are replaced by
the Taylor coefficients of a single function of $P$ and $Q$.

On the analytic side, the Taylor coefficients of the slope have a
representation as convergent series of ratios of Gamma functions,
valid for a monomial potential perturbed by sufficiently low powers. On the numerical side, the
same power series, summed at a finite endpoint, give the coefficients
$a_n$ to high precision: the first sixty of them are consistent with a
square-root branch point at the value of $r$ found from the TBA.

The closed formulae for the first three coefficients raise the question
whether the cubic equation also gives exact expressions at higher
orders. The second coefficient~\eqref{art:explicit:a2-finite} has a
very simple form, while the formula~\eqref{v4:a3-cft} which we have
proposed for the third one contains the trigamma function. It
would be interesting to derive this formula from the cubic equation as
well. The Gamma sums of Section~\ref{v52:analytic} are a natural
starting point: at first order they are evaluated in closed
form by Gauss's summation formula, but at higher orders they are nested, and their reduction to a more compact form
remains open.

A numerical study shows where the difficulty lies. The Taylor
coefficients of the Stokes ratio are not independent: the functional
relation~\eqref{v4:T-system} fixes a large
part of them in terms of the others. Using several hundred digits, we
found that those entering the first three coefficients are, apart from
a factor made of powers of $5$ and of the Gamma functions which appear
in~\eqref{art:first-energy}, combinations of $\pi$, logarithms and
trigamma functions, as in~\eqref{v4:a3-cft}. The coefficient $a_4$ depends on four further
Taylor coefficients: those of $P^4$ and $Q^4$, which already appear
when $Q$ or $P$ vanishes, and two mixed ones. We found
no expression for these four numbers, nor for $a_4$ itself, in terms of
constants of the same type. A closed formula for $a_4$, if it exists,
is therefore likely to contain new constants.

The separation between the steps which depend on the model and the
study of a single differential equation suggests two
generalisations. The first one concerns the excited states
of the scaling Lee--Yang model. In the conformal case they correspond
to Schr\"odinger equations whose potentials have additional double
poles, at which all the solutions are single-valued~\cite{BLZ2003Higher};
for the cubic equation an example of this kind was studied
in~\cite{AshokDowningKarimiSudhakarTateo2026}. In the massive case,
the excited states have been associated with solutions of the modified
sinh-Gordon equation with additional singular
points~\cite{BazhanovLukyanov2014}. It would be interesting to see
whether, at small $r$, these problems can also be reduced to the
same conformal equations with a deformed potential, and to compare the
resulting expansions with the excited-state TBA
equations~\cite{BLZ1997FiniteVolume,DoreyTateo1996Excited}.

The second generalisation concerns other models. A massive ODE/IM correspondence
is known for the sine-Gordon and sinh-Gordon models at generic
coupling~\cite{LukyanovZamolodchikov2010}, and we expect our method to
extend to these cases, with some modifications. For the sine-Gordon
model the cubic term is replaced by the general power of the coordinate
considered in Section~\ref{v52:analytic}, and for rational $M$, which
corresponds to the minimal models, a change of variable makes the
conformal potential polynomial~\cite{DoreyDunningGliozziTateo2008}. The field
equation~\eqref{v74:intro-mshg} keeps its form under the same change of
variable, with $p(z,\lambda)$ replaced by another polynomial, and we expect the
reduction to lead again to a polynomial potential. The Stokes ratio
would then be replaced by the cross-ratios of the rotated slopes, and
cross-ratios of this kind solve the Y-systems of these
models~\cite{GliozziTateo1996}. Statement~(III) should follow, as in
Section~\ref{art:bridge:energy-coefficients}, from the large-rapidity
behaviour, with the periods of the new potential. A massive correspondence is also known for the
Bullough--Dodd and Fateev
models~\cite{DoreyFaldellaNegroTateo2013,Lukyanov2013Fateev},
for the affine Toda field
theories~\cite{ItoLocke2014,AdamopoulouDunning2014,ItoShu2018}, where
the linear problem becomes a differential equation of higher order,
and for the $\mathrm{T}\bar{\mathrm{T}}$-deformed sinh-Gordon
model~\cite{AraminiBrizioNegroTateo2023}. The same method could be
applied to these cases.

\section*{Acknowledgements}

We thank Nicol\`o Brizio, Patrick Dorey, Max Downing, Faisal Karimi and
Stefano Negro, and in particular Sujay Ashok
and Nicol\`o Primi, for collaboration on closely related problems and
for many discussions. This project was started about five years ago,
when part of the understanding was already in place. Its completion,
however, was made possible by what we learned in the recent
work~\cite{AshokPrimiTateo2026}, and by the use of the AI assistants
Claude (Anthropic) and ChatGPT (OpenAI), which we used to cross-check
our results and numerical calculations, as well as to assist in
editing the text. This work is partially supported by the INFN project
SFT.

\appendix

\section{Decay of the transported solutions}
\label{v4:app-technical}
\label{v4:app-decay}

We show that, if $y$ is the solution of the cubic equation which
decays at large positive $x$, the function $g\,y(f)$ of
Section~\ref{art:bridge:higher-orders} decays exponentially at large
distance on the physical slice. The proof has three steps. We first
bound the field at zero parameters, then use these bounds to control
the change of coordinate along the characteristics
of~\eqref{art:detail-031}, and finally extend the result to all orders
in $\lambda$ and $\mu$ by induction.

\emph{The field at zero parameters.} Consider first the positive ray $z=t=\rho$ of the physical slice, at
$\lambda=\mu=0$. By~\eqref{v145:F-definition}, the field is $F(w)$, with $w=zt$, and the function
$\delta$ of~\eqref{art:detail-101} is $\delta=F-\tfrac34\log w$. On a
function of $w$, $\partial_z\partial_t$ acts as $(d/dw)\,w\,(d/dw)$,
which annihilates $\log w$, and the field
equation~\eqref{v137:delta-equation} becomes
\eq
 (wF')'=2w^{3/2}\sinh2\delta.
 \label{art:detail-094}
\en
The function $\delta$ is positive. Indeed, it is large near the origin
and it tends to zero at infinity, and at a negative minimum the
left-hand side of \eqref{art:detail-094}, which is also equal to
$(w\delta')'$, would be non-negative, while the right-hand side would
be negative. The positivity of $\delta$ gives the first of the bounds
below. Moreover, by~\eqref{art:detail-094}, $wF'$ increases, from zero
at the origin, where $F$ is regular, to $3/4$ at infinity, where
$\delta$ vanishes, and this gives the second:
\eq
 e^{-2F(w)}<w^{-3/2},\qquad 0<wF'(w)<\frac34.
 \label{art:bridge-radial-bounds}
\en

\emph{The change of coordinate at zero parameters.} Here the
coefficient in \eqref{art:detail-031} is
$b=t^3e^{-2F(zt)}$. A solution of \eqref{art:detail-031} does not
change when $z$ and $t$ vary together along the curves
\eq
 \frac{dz}{dt}=-t^3e^{-2F(zt)}.
 \label{art:bridge-characteristic-equation}
\en
Let $f_0(z,t)$ be the solution which reduces to $z$ at $t=0$. Its
value at a given point is the value of $z$ at which the curve through
that point starts. Along these curves $z$ decreases as $t$ grows. The
curve which ends at the point $z=t=\rho$ therefore starts, at $t=0$,
from a point $z=f_0(\rho,\rho)$ which is larger than $\rho$, and
$z\geq\rho$ all along it. Differentiating \eqref{art:detail-031} with
respect to $z$, and using $d/dt=\partial_t-b\,\partial_z$ along the
curve, we find that the derivative $f_{0,z}$ of $f_0$ with respect to
$z$ satisfies
\eq
 \frac{d}{dt}f_{0,z}=b_z\,f_{0,z}.
 \label{art:detail-097}
\en
The derivative $b_z$, with the bounds which follow
from~\eqref{art:bridge-radial-bounds}, is
\eq
 -\frac32\,t^{3/2}z^{-5/2}\leq b_z=-2t^4F'(zt)\,e^{-2F(zt)}\leq0.
 \label{v145:bz-bounds}
\en
At $t=0$ the derivative $f_{0,z}$ is equal to one. Since $z\geq\rho$
along the curve, the bound~\eqref{v145:bz-bounds} gives
\eq
 \int_0^\rho|b_z|\,dt\leq\frac32\,\rho^{-5/2}\int_0^\rho t^{3/2}\,dt
 =\frac35,
 \label{v145:bz-integral}
\en
and integrating~\eqref{art:detail-097} we find
\eq
 f_0(\rho,\rho)\geq\rho,\qquad
 e^{-3/5}\leq f_{0,z}(\rho,\rho)\leq1.
 \label{art:bridge-characteristic-bounds}
\en
These are the two bounds used in Section~\ref{art:bridge:higher-orders}:
the factor $g=f_{0,z}^{-1/2}$ lies between $1$ and $e^{3/10}$.

The same curves also give an upper bound on $z$. By
\eqref{art:bridge-radial-bounds} and $z\geq\rho$, along the curve
\eq
 0\leq-\frac{dz}{dt}\leq t^{3/2}z^{-3/2}\leq t^{3/2}\rho^{-3/2},
 \qquad
 \rho\leq z\leq\rho+\rho^{-3/2}\int_0^\rho t^{3/2}dt=\frac75\,\rho .
 \label{v4:z-upper}
\en

\emph{Higher orders.} In the expansion in $\lambda$ and $\mu$, the corrections to $f$
satisfy linear equations along the same curves, obtained by expanding
\eqref{art:detail-031}. Their sources contain the coefficients of the
field and the corrections to $f$ of lower order. By
\eqref{v4:field-covariance}, on these curves each coefficient of the
field is a power of $z$ or of $t$ times a function of $zt$. By the
construction of Section~\ref{art:bridge:field-equations}, and by local estimates for
the equations which these functions satisfy, each of them grows at
most as a power of $zt$, together with any finite number of its
derivatives. Since $\rho\leq z\leq7\rho/5$ and $0\leq t\leq\rho$, all
these coefficients grow at most as powers of $\rho$ along the whole
curve. Moreover the integral of $|b_z|$ along the curve is at most
$3/5$, by~\eqref{v145:bz-integral}, so that the integrating factor of the linear
equations stays finite. By induction on the order, each correction to
$f$, and each of the derivatives which are needed at that order, grows
at most as a power of $\rho$.

Expanding $g\,y(f)$ in $\lambda$ and $\mu$, we find at each
order the derivatives of $y$ at $f_0$, which decay exponentially,
multiplied by factors which grow at most as powers of $\rho$. The decay
therefore holds order by order. The statement concerns the
coefficients of the expansion: at finite $\lambda$ and $\mu$, a
correction to $f$ which grows as a power of $\rho$ need not remain
small at large distance. The rays
$(z,t)=(\omega^k\rho,\omega^{-k}\rho)$ are treated in the same way,
after a rotation of the two coordinates in opposite directions.

\section{Proof of the Gamma-sum representation}
\label{v52:gamma-appendix}

In this appendix we prove~\eqref{v52:gamma-slope-limit}, and the
statements on the growing factor $\mathcal E_\ell$ made in
Section~\ref{v52:gamma-limit}, under the
assumption~\eqref{v52:gamma-assumption} on the powers of the
perturbation, that is for $d_\alpha<3/4$. Throughout, the total degree in the couplings is kept
fixed. Every statement therefore concerns a finite number of
coefficients, and the constants which appear may depend on the degree.

\emph{Large-$\ell$ behaviour of the factors $\Lambda^\pm_d$.} Including
the next term of Stirling's formula~\eqref{v137:stirling}, a ratio of
Gamma functions behaves at large $\ell$ as~\cite{NISTHandbook2010}
\eq
 \frac{\Gamma(\ell+a)}{\Gamma(\ell+b)}=\ell^{a-b}\left[1+
 \frac{(a-b)(a+b-1)}{2\ell}+O\bigl(\ell^{-2}\bigr)\right],
 \label{v137:gamma-ratio-asymptotic}
\en
for fixed $a$ and $b$. Applying it to the two ratios
in~\eqref{v137:gamma-ratio}, and multiplying the two expansions, we
find
\eq
 \Lambda^{\pm}_d(\ell,D)=\ell^{2d-2}\left[1+
 \frac{(d-1)(2D-d\pm\nu)}{\ell}+O\bigl(\ell^{-2}\bigr)\right].
 \label{v52:gamma-weight-asymptotic}
\en
In particular, $\Lambda^\pm_d$ behaves as $\ell^{2d-2}$ at leading
order.

We multiply the recurrence~\eqref{v52:gamma-transfer} by the product
of the couplings, and sum over all the sequences. In the second term
on its right-hand side, the last power $\alpha$ of each sequence brings
the factor $\widehat{\mathcal U}_\alpha\Lambda^\pm_{d_\alpha}$, which
by~\eqref{v52:gamma-weight-asymptotic} is close to
$\widehat{\mathcal U}_\alpha\ell^{2d_\alpha-2}$, while the sum over the
remaining powers gives $H^\pm_\ell$ again. Hence, at leading order in
$\ell$,
\eq
 H^{\pm}_\ell=\Bigl[1+\sum_\alpha\widehat{\mathcal U}_\alpha\,
 \ell^{2d_\alpha-2}+\cdots\Bigr]\,H^{\pm}_{\ell-1}.
 \label{v145:leading-transfer}
\en
Here the dots stand for corrections which are discussed below. The
powers with $d_\alpha<1/2$ give a factor whose product over $\ell$
converges. Those with $d_\alpha\geq1/2$, that is with $\alpha\geq M-1$,
give a product which diverges, and they build up the growing
factor~\eqref{v52:gamma-growing-factor}.

\emph{Removal of the growing factor.} To separate the part of the
generating functions which diverges, we divide them by the
factor~\eqref{v52:gamma-growing-factor}, and note how this factor
changes from $\ell-1$ to $\ell$:
\eq
 \widetilde H^{\pm}_\ell=\frac{H^{\pm}_\ell}{\mathcal E_\ell},\qquad
 \frac{\mathcal E_\ell}{\mathcal E_{\ell-1}}
 =1+\sum_{d_\alpha\geq1/2}\widehat{\mathcal U}_\alpha\,\ell^{2d_\alpha-2}
 +\cdots.
 \label{v52:gamma-cutoff-difference}
\en
At fixed degree, \eqref{v52:gamma-transfer} gives the coefficients of
$H^{\pm}_\ell$ in terms of those of $H^{\pm}_{\ell-1}$, by a finite
number of substitutions. We divide the result by the ratio
in~\eqref{v52:gamma-cutoff-difference}, and expand at large $\ell$.
For the powers with $d_\alpha\geq1/2$, the leading terms given
by~\eqref{v52:gamma-weight-asymptotic} are cancelled by the change of
$\mathcal E_\ell$. The remaining terms have three origins. The first are the
corrections of relative order $1/\ell$
in~\eqref{v52:gamma-weight-asymptotic}. The second come from the
dependence of $\Lambda^\pm_d$ on $D$. When $H^\pm_\ell$ is written as
$\mathcal E_\ell\widetilde H^\pm_\ell$, the value of $D$ in each factor
$\Lambda^\pm_d$ contains the increments $d_\alpha$ of the couplings
which come from $\mathcal E_\ell$. Expanding $\Lambda^\pm_d$ in these
increments, we find its derivatives with respect to $D$, and the
$j$-th derivative is multiplied by terms which grow at most as the
$j$-th power of the exponent of $\mathcal E_\ell$. By the large-$\ell$
expansion of the ratios of Gamma functions, of
which~\eqref{v52:gamma-weight-asymptotic} gives the first terms, each
derivative lowers the power of $\ell$ by one unit, while each power of
the exponent raises it by $2d_\alpha-1$, which is smaller than one
half. The third are products of two terms of the type
which appears in~\eqref{v52:gamma-cutoff-difference}. Since all the
increments are smaller than $3/4$, all these terms decrease faster than
$1/\ell$ by a power of $\ell$, possibly multiplied by powers of
$\log\ell$. We find
\eq
 \widetilde H^{\pm}_\ell
 =\Bigl[1+\sum_{d_\alpha<1/2}\widehat{\mathcal U}_\alpha\,
 \ell^{2d_\alpha-2}+\dots\Bigr]\,
 \widetilde H^{\pm}_{\ell-1},
 \label{v52:gamma-summable-transfer}
\en
where the dots denote terms whose sum over $\ell$ converges
absolutely, and the bracket acts on the finitely many coefficients
which are kept. The infinite product of these brackets converges.
Hence the functions $\widetilde H^{\pm}_\ell$ tend, coefficient by
coefficient, to limits $\widetilde H^{\pm}_\infty$ which start with one,
and their successive differences are absolutely summable. The factor $\mathcal E_\ell$ is
the same for the two signs, and it cancels in the difference of
logarithms which defines $\mathcal B(\ell)$
in~\eqref{v52:gamma-log-difference}. This proves the absolute
convergence of the series~\eqref{v52:gamma-telescoping}, and the existence of the limit
in~\eqref{v52:gamma-slope-limit}.

\emph{Identification of the limit.} To compare each solution with its
value without the perturbation, we write the
series~\eqref{v52:gamma-frobenius} as an average over $\ell$, as in
Section~\ref{v52:gamma-limit}. For this purpose we introduce the weights
\eq
 \Pi^\pm_\ell(Z)=\frac{Z^{2\ell}/[\Gamma(\ell+1)\Gamma(\ell+1\pm\nu)]}
 {\sum_{\ell'\geq0}Z^{2\ell'}/[\Gamma(\ell'+1)\Gamma(\ell'+1\pm\nu)]},
 \label{v137:weights}
\en
where $Z$ is the variable~\eqref{v52:gamma-z}. They are positive, and
their sum is one. They are proportional to the terms of the
unperturbed series~\eqref{v52:gamma-unperturbed}, and therefore they
are concentrated near $\ell=Z$, in a region of width of order
$\sqrt Z$. Outside the region $|\ell-Z|\leq\sqrt Z\log Z$ their total
weight, even when multiplied by a power of $\ell$, decreases faster
than any power of $Z$. Dividing~\eqref{v52:gamma-frobenius} by its
terms with $n=0$, which form $\chi^{(0)}_{\pm\nu}$, we find
\eq
 \frac{\chi_{\pm\nu}(x)}{\chi^{(0)}_{\pm\nu}(x)}
 =\sum_{\ell\geq0}\Pi^\pm_\ell(Z)\sum_{n,\alpha_1,\dots,\alpha_n}
 \frac{Z^{2D}\,\Gamma(\ell+1)\,\Gamma(\ell+1\pm\nu)}
      {\Gamma(\ell+1+D)\,\Gamma(\ell+1+D\pm\nu)}\,
 H^{\pm}_{\alpha_1\dots\alpha_n}(\ell)
 \prod_{s=1}^{n}\widehat{\mathcal U}_{\alpha_s}.
 \label{v52:gamma-bessel-average}
\en
Inside the region $|\ell-Z|\leq\sqrt Z\log Z$, the factor in front of
$H^\pm$ in~\eqref{v52:gamma-bessel-average} and the exponent of
$\mathcal E_\ell$ satisfy
\eq
 \begin{aligned}
 \frac{Z^{2D}\,\Gamma(\ell+1)\,\Gamma(\ell+1\pm\nu)}
      {\Gamma(\ell+1+D)\,\Gamma(\ell+1+D\pm\nu)}
 &=\Bigl(\frac Z\ell\Bigr)^{2D}\Bigl[1+O\Bigl(\frac1\ell\Bigr)\Bigr],\\
 \ell^{2d_\alpha-1}\Bigl(\frac Z\ell\Bigr)^{2d_\alpha}
 &=Z^{2d_\alpha-1}+O\bigl(Z^{2d_\alpha-3/2}\log Z\bigr).
 \end{aligned}
 \label{v52:gamma-centred-factors}
\en
The second relation shows the effect of the factor
$(Z/\ell)^{2d_\alpha}$ which accompanies each power of
$\widehat{\mathcal U}_\alpha$: it changes $\mathcal E_\ell$ into $\mathcal E_Z$, up to
terms which tend to zero since $d_\alpha<3/4$. The same holds for the
logarithm which appears when $\alpha=M-1$. The correction in the first relation depends on $D$, which also
contains the increments of the couplings coming from $\mathcal E_\ell$.
Since its term of order $\ell^{-j}$ is a polynomial of degree at most
$2j$ in $D$, it gives contributions of order $\ell^{j(4d_\alpha-3)}$,
up to logarithms, which again tend to zero. Therefore
\eq
 \frac{1}{\mathcal E_Z}\,
 \frac{\chi_{\pm\nu}(x)}{\chi^{(0)}_{\pm\nu}(x)}
 =\sum_{|\ell-Z|\leq\sqrt Z\log Z}\Pi^\pm_\ell(Z)\,
 \widetilde H^{\pm}_\ell\,\bigl[1+o(1)\bigr]+\dots,
 \label{v52:gamma-centred-average}
\en
where the dots denote terms which decrease faster than any power of
$Z$. Since $\widetilde H^{\pm}_\ell$ tends to $\widetilde H^{\pm}_\infty$,
we find
\eq
 \lim_{x\to\infty}\frac{1}{\mathcal E_Z}\,
 \frac{\chi_{\pm\nu}(x)}{\chi^{(0)}_{\pm\nu}(x)}
 =\widetilde H^{\pm}_\infty .
 \label{v52:gamma-connection}
\en
Moreover, $\mathcal E_\ell/\mathcal E_Z$ tends to one in the region
of~\eqref{v52:gamma-centred-average}, since the exponent of
$\mathcal E_\ell$ changes by terms of order $Z^{2d_\alpha-3/2}\log Z$
across it. By~\eqref{v52:gamma-cutoff-difference}, the
limit~\eqref{v52:gamma-connection} also shows that the ratio of the two
sides of~\eqref{v52:gamma-approximation} tends to one, as anticipated in
Section~\ref{v52:gamma-limit}. By~\eqref{v52:gamma-growing-check},
$\mathcal E_Z$ reproduces the factor
$x^{-\mathcal U_{M-1}/2}$ and the sum in the exponent
of~\eqref{v52:gamma-growth}, up to a constant factor which is the same
for the two solutions. Up to this factor, the left-hand side
of~\eqref{v52:gamma-connection} is the ratio between the coefficient of
the growing exponential in $\chi_{\pm\nu}$ and its value without the
perturbation. In the decaying solution~\eqref{v52:gamma-combination}
the growing parts of the two terms cancel, so that $\mathfrak m$ is
minus the ratio of the two growing coefficients. Dividing by the value
without the perturbation, we find that $\mathfrak m/\mathfrak m_0$ is
the ratio of $\widetilde H^{-}_\infty$ and $\widetilde H^{+}_\infty$, which
is~\eqref{v52:gamma-slope-limit}.

\begingroup
\small
\bibliographystyle{unsrt}
\bibliography{lee_yang_uv_refs}
\endgroup
\end{document}